%% file: main.tex
\pdfoutput=1
\documentclass[10pt, conference, letterpaper]{IEEEtran}
\IEEEoverridecommandlockouts
\usepackage{cite}
\usepackage{amsmath,amssymb,amsfonts}
\usepackage{amsthm}
\usepackage{graphicx}
\usepackage{textcomp}
\usepackage[dvipsnames,table,xcdraw]{xcolor}
\usepackage{colortbl}
\usepackage{subcaption}
\usepackage{algorithm}
\usepackage{algorithmic}
\usepackage{multirow}
\usepackage{array}
\usepackage{makecell}
\usepackage{caption}
\usepackage{tikz}
\usepackage{graphicx}
\usepackage{subcaption}
\usepackage{booktabs}
\usepackage{ragged2e} 
\usepackage{xspace}
\usepackage{pifont}
\usepackage{hyperref}
\usepackage{cleveref}
\colorlet{phaseI}{rgb:red!2,65;green!30,60;blue!20,125}
\colorlet{phaseII}{rgb:red!2,65;green!30,90;blue!20,125}
\colorlet{phaseIII}{rgb:red!60,100;green!20,90;blue!30,125}
\newcommand{\Comment}[1]{\hfill$\triangleright$ \textit{#1}}
\usepackage{inconsolata}
\usepackage{tcolorbox}
\theoremstyle{plain}

\newtheorem{proposition}{Proposition}

\theoremstyle{definition}
\newtheorem{assumption}{Assumption}

\newtheorem{insight}{Insight}

\newcommand{\best}[1]{\textcolor{red}{\textbf{#1}}}
\newcommand{\second}[1]{\textcolor{blue}{\textbf{#1}}}

\newcommand{\down}[1]{{\color{BlueGreen}$\downarrow$#1}}
\newcommand{\venue}[1]{{\scriptsize\color{gray}[#1]}}
\newcommand{\std}[1]{$_{\pm\text{\scriptsize #1}}$}

\graphicspath{{figures/}}

\hypersetup{pdfauthor={Beining Wu, Jun Huang, Liang Dong}, pdftitle={NETSTOP: Network-Aware Test-Time Scaling for LLM Reasoning at the Edge}, pdfkeywords={Test-Time Compute Scaling, Reasoning Models, Small Language Models, LLM Cascades, Optimal Stopping, Edge AI}}
\def\BibTeX{{\rm B\kern-.05em{\sc i\kern-.025em b}\kern-.08em
    T\kern-.1667em\lower.7ex\hbox{E}\kern-.125emX}}
\usepackage{eso-pic}
\begin{document}

\title{NETSTOP: Network-Aware Test-Time Scaling \\ for LLM Reasoning at the Edge}

\author{\IEEEauthorblockN{Beining Wu\IEEEauthorrefmark{1}, Jun Huang\IEEEauthorrefmark{1}, and Liang Dong\IEEEauthorrefmark{2}}
\IEEEauthorblockA{\IEEEauthorrefmark{1}Department of Electrical Engineering and Computer Science, South Dakota State University, Brookings, SD 57007, USA\\
\IEEEauthorrefmark{2}Department of Electrical and Computer Engineering, Baylor University, Waco, TX 76798, USA\\
Email: Wu.Beining@jacks.sdstate.edu, Jun.Huang@sdstate.edu, Liang\_Dong@baylor.edu}}

\maketitle
\AddToShipoutPictureFG*{\AtPageLowerLeft{\raisebox{0.3in}{\makebox[\paperwidth]{\parbox[b]{\textwidth}{\centering\scriptsize Accepted to IEEE INFOCOM 2027. \copyright~2027 IEEE. Personal use of this material is permitted. Permission from IEEE must be obtained for all other uses, in any current or future media, including reprinting/republishing this material for advertising or promotional purposes, creating new collective works, for resale or redistribution to servers or lists, or reuse of any copyrighted component of this work in other works.}}}}}
\newcommand{\Name}{\textbf{\texttt{NETSTOP}}\xspace}
\newcommand{\name}{\textbf{\texttt{NETSTOP}}\xspace}
\begin{abstract}
Small reasoning models bring test-time scaling to the edge, where accuracy improves with
longer reasoning while data remains on device. Yet on a weak embedded accelerator, every
reasoning token costs time, while a far more capable frontier model is one call away over a
variable-bandwidth link. Existing systems address only part of this problem.
Efficient-reasoning methods stop a single model without considering the network, while routers
commit each query before its difficulty is revealed. We propose \name, a network-aware
optimal-stopping framework that decides after every reasoning token whether to continue
locally, answer, or escalate the partial reasoning trace to a frontier model. \name measures
reasoning progress through information velocity, defined as the rate at which step entropy
decreases per token, using logits already produced during decoding. It then applies a
bandwidth-adaptive two-threshold rule and a priced coordinator for shared-link contention. On
a Jetson testbed, \name achieves the highest utility across all tested bandwidths, remains
within five accuracy points of the frontier model while escalating only 58\% of queries, and
reduces service-level agreement violations under contention from 88\% to 20\%. We found that
bandwidth not only filters the stopping decision after the fact, but also determines the
stopping point itself.
\end{abstract}


\input{sections/introduction}
\input{sections/motivation}
\input{sections/system_design}
\input{sections/theory}
\input{sections/implementation}
\input{sections/evaluation}
\input{sections/related_work}
\input{sections/conclusion}
\input{sections/appendix}

\section*{Acknowledgment}
This work was supported in part by the South Dakota Board of Regents Competitive Research Grant (CRG) Program, and in part by the South Dakota State University Research, Scholarship and Creative Activity (RSCA) Challenge Fund.

This work used resources provided through allocation CIS261777 from the Advanced Cyberinfrastructure Coordination Ecosystem: Services \& Support (ACCESS) program, which is supported by U.S.~National Science Foundation grants \#2138259, \#2138286, \#2138307, \#2137603, and \#2138296.

\bibliographystyle{IEEEtran}
\bibliography{ref}
\end{document}

%% file: sections/introduction.tex
\section{Introduction}
\label{sec:introduction}

\IEEEPARstart{R}{easoning} models such as OpenAI's o1~\cite{OpenAI2024ARXIV} and
DeepSeek-R1~\cite{Guo2025Nature} improve on difficult problems by spending additional test-time
computation before answering~\cite{Snell2024ARXIV,Brown2024ARXIV,Lightman2024ICLR,Zhang2025ARXIVa}. Distilled
small reasoning models now bring this ability to phones, robots, and embedded
accelerators~\cite{Cai2025TST,He2024TMC,Qu2025COMST,Wang2025TIST,Wu2026TNSE,Wu2026TMC,Wu2026IPCCC}, where on-device inference keeps data local~\cite{Duan2023COMST,Ding2026MNET,Ding2026ICDCS,Ding2026ARXIVEASE,Wu2026TMM,Ding2026ARXIVLineage,Ding2026ARXIVQuantum}
and stays available under poor connectivity~\cite{Wu2026ICDCS,Wu2025RACS}. At the edge, however, thinking is no longer
cheap. Each thinking token costs time on a weak accelerator, and much of that time is
wasted~\cite{Yang2025ARXIV,Chen2024ARXIV,Wu2025ARXIV}. Meanwhile a far more capable frontier model is one
call away over a shared link whose bandwidth varies~\cite{Wu2026ARXIVPolicyDrift}. How long the small model should think,
and who should produce the answer, become network questions.

\begin{figure}[t]
\centering
\includegraphics[width=0.9\columnwidth]{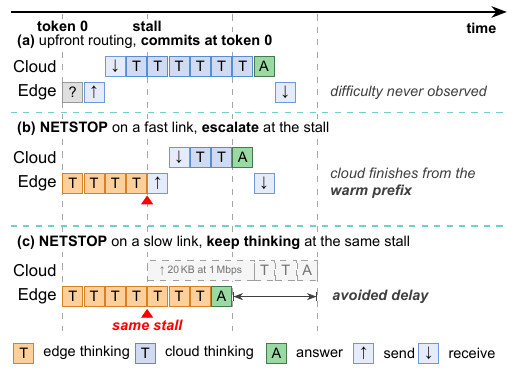}
\caption{(a) Upfront routing commits at token 0, blind to difficulty. (b)(c) \name acts
at the stall; a fast link ships the warm prefix to the cloud, while on a slow link the
local answer lands before an escalation would.}
\label{fig:paradigm}
\end{figure}

Two lines of work approach this problem from opposite ends. Efficient-reasoning methods trim
the chain on one device. HALT-CoT~\cite{Laaouach2025ICML} stops on answer entropy,
DEER~\cite{Yang2025ARXIVb} exits on confidence, Step-Entropy~\cite{Li2026ICLR} prunes
low-entropy steps, and Plan-and-Budget~\cite{Lin2026ICLR} fixes the thinking budget before
decoding begins. Serving-side methods instead decide which model answers. Cascades and routers
score a question's difficulty and commit it to a model up
front~\cite{He2024TMC,Yuan2025MOBIHOC,Dong2025ARXIV,Ong2025ICLR,Huang2018TCCN} (Fig.~\ref{fig:paradigm}(a)), and
distributed serving systems such as EdgeShard~\cite{Zhang2024IoTJ} and
HALO~\cite{Zheng2026INFOCOM} spread a fixed inference workload over edge devices and links~\cite{Ding2026JSAC,Tchalla2026ARXIV,Okolo2026ARXIV}.

Each line solves half of the problem. The stoppers decide when to act but cannot ask for help.
Their action space contains no stronger model, and their thresholds contain no network. The
routers can ask, but they commit before any reasoning runs, even though a question reveals its
difficulty only as the trace unfolds. Fig.~\ref{fig:paradigm}(b) and (c) show what falls
between the two lines. The same stalled trace should escalate on a fast link, while on a slow
link the transfer takes longer than the local thinking it would replace, and the right action
is to keep thinking. In our preliminary experiments, the utility-maximizing escalation fraction
rises by 20 to 30 percentage points from 1 to 100\,Mbps, and a stopping policy tuned at any
single bandwidth is beaten at every other. \emph{How to couple the stopping decision of a
reasoning model to the network it runs over, and to the reasoners that share that network,
remains an open problem.}

We propose \name, a network-aware optimal-stopping rule for edge reasoning. After every
thinking token, \name decides whether the model keeps thinking, commits its answer, or
escalates its partial chain of thought to the frontier model. The core idea is to drive all
three actions with one free signal, \emph{information velocity}, the rate at which step entropy
falls across thinking tokens. Low velocity means local reasoning has stalled; bandwidth then
sets the bar, and the stalled question escalates only when the frontier model's expected gain
exceeds what the link charges. Specifically, the key designs of \name are:

\begin{itemize}
\item A two-threshold stopping rule derived from an optimal-stopping formulation, in which an
information-velocity threshold sets when the model acts and a bandwidth-priced entropy bar
selects who answers, so stopping and escalation form one decision rather than an efficient
stopper followed by a separate router.

\item A decode-loop implementation that reads information velocity from logits already produced
during decoding, in 0.42\,ms per token, or 1.68\% of the per-token generation time, and acts on
a two-dimensional stop-or-escalate region over velocity and step entropy.

\item A priced coordinator that raises the cost of escalation as contention on the shared link
grows, so concurrent reasoners think locally instead of saturating the link~\cite{Huang2018TNSM,Ding2025IPCCC}.
\end{itemize}

To our knowledge, \name is the first optimal-stopping rule for explicit chain-of-thought
reasoning in which bandwidth enters the per-token continue, stop, or escalate decision
analytically, and the first to coordinate concurrent reasoners by pricing their stopping
thresholds. We implement \name on a testbed of three NVIDIA Jetson devices~\cite{Wu2026IoTJ} running
DeepSeek-R1-Distill-Qwen-1.5B, with a frontier model reached over a metered API, and evaluate
it against cloud-only, edge-only, efficient-reasoning, and upfront-routing baselines. Across
all tested bandwidths \name achieves the highest utility, including against cloud-only
inference, and stays within about 5 percentage points of the frontier model's accuracy ceiling
while escalating 58\% of questions. Its margin over the strongest upfront router widens from
0.030 at 100\,Mbps to 0.037 at 1\,Mbps. Under contention, the coordinator cuts the
service-level agreement (SLA) violation rate from 88\% to 20\%. The rule also transfers to a
second on-device model and to MATH and MMLU.

%% file: sections/motivation.tex
\section{Background and Motivation}
\label{sec:motivation}

\subsection{Reasoning Model Inference at the Edge}

\noindent\textbf{Reasoning models.}
Reasoning models such as DeepSeek-R1~\cite{Guo2025Nature} and OpenAI's o1~\cite{OpenAI2024ARXIV} produce a long internal chain before answering a question. This extra computation helps on hard problems~\cite{Snell2024ARXIV}, but much of it is wasted. The model keeps reasoning after reaching the right answer on easy questions, and more steps rarely change the outcome on questions beyond its capability~\cite{Yang2025ARXIV}. The value of continued reasoning is therefore not known before decoding starts.

\noindent\textbf{Two models, one link.}
We study this problem in a two-model deployment~\cite{Cai2025TST,Zhang2024IoTJ,He2024TMC,Huang2019TII,Wu2026ARXIVEdgeCloud}. A small reasoning model, DeepSeek-R1-Distill-Qwen-1.5B at INT4, thinks on device on a Jetson AGX Orin, while a more accurate frontier model is reachable only over a shared link with time-varying bandwidth and charges transmission time that grows as bandwidth falls~\cite{Wu2026TON,Huang2025TMC}. After each thinking token, should the model keep thinking, stop and answer now, or escalate its reasoning state to the frontier model? Doing this well requires a free signal that detects when local reasoning has stopped paying off, and a stopping decision that moves with the network.

\subsection{Insight: Information Velocity as a Free Progress Signal}
\label{insight1}

\begin{tcolorbox}
\begin{insight}
The entropy decrease rate during reasoning steps, computed from existing logits without an extra forward pass, predicts whether the local trace will end in a correct answer.
\end{insight}
\end{tcolorbox}

\begin{figure}[t]
\centering
\includegraphics[width=0.42\columnwidth]{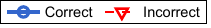}\\[-1pt]
\begin{subfigure}[t]{0.49\columnwidth}
\centering
\includegraphics[width=\columnwidth]{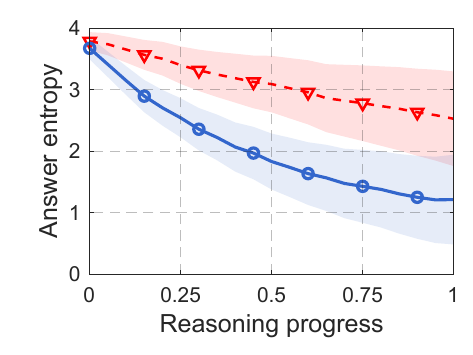}
\caption{Entropy trajectory.}
\label{fig:signal-a}
\end{subfigure}
\hfill
\begin{subfigure}[t]{0.49\columnwidth}
\centering
\includegraphics[width=\columnwidth]{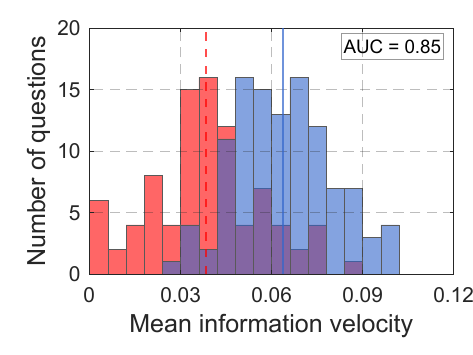}
\caption{Velocity distribution.}
\label{fig:signal-b}
\end{subfigure}
\caption{Information velocity as a free progress signal. (a)~Correct traces (blue) show a sustained entropy decrease; incorrect traces (red) plateau early (bands: $\pm1$ std). (b)~The per-question mean velocity $\bar{v}$ separates the two classes (AUC $0.85$).}
\label{fig:signal}
\end{figure}

At every step, a reasoning model emits a distribution over the next token. We measure the step entropy $H_t$ of that distribution and define the \emph{information velocity} $\bar{v}_t$ as the exponentially weighted rate at which entropy falls between consecutive steps~\cite{Wu2026COMST,Wu2026MNET}. While the model moves toward an answer, entropy decreases steadily and $\bar{v}_t$ stays positive; when it stalls or produces low-value tokens, entropy flattens and $\bar{v}_t$ approaches zero. Fig.~\ref{fig:signal-a} confirms this pattern on GSM8K. Traces that the model eventually answers correctly show a sustained entropy decrease, while incorrect traces plateau early. Because $H_t$ comes from logits already produced during decoding, tracking $\bar{v}_t$ needs only a running average, with no extra forward pass and no auxiliary model.

Over 200 GSM8K~\cite{Cobbe2021ARXIV} traces, a single threshold on information velocity separates questions that the model eventually answers correctly from those it does not with an area under the curve (AUC) of 0.85, against 0.60 for token count and 0.74 for maximum-token probability. Self-evaluation prompting comes closest at 0.83 but requires an extra forward pass at every step, while $\bar{v}_t$ adds none. In Fig.~\ref{fig:signal-b}, the per-question mean velocity of correct and incorrect traces forms two distinct distributions.

\noindent\textbf{Opportunities of velocity-driven stopping.}
Once $\bar{v}_t$ falls below a threshold $\bar{v}^*$, further local thinking is unlikely to change the answer, so the model can act. Whether it should commit its own answer or ask the frontier model, and how patient the rule should be, are not properties of the model alone. They depend on the network.

\subsection{Insight: Network Cost Reshapes the Stopping Point}
\label{insight2}

\begin{tcolorbox}
\begin{insight}
A bandwidth-fixed stopping threshold either over-thinks at high bandwidth or under-thinks at low bandwidth. The optimal stopping point must shift with network state.
\end{insight}
\end{tcolorbox}

The simplest use of the signal is a fixed rule that stops whenever $\bar{v}_t < \bar{v}^*$ for a constant $\bar{v}^*$. This rule ignores who produces the answer. Escalation buys the frontier model's accuracy at a transmission time that scales inversely with bandwidth, so the point at which asking is worth it moves with the network.

\begin{figure}[t]
\centering
\begin{subfigure}[t]{0.48\columnwidth}
\centering
\includegraphics[width=\columnwidth]{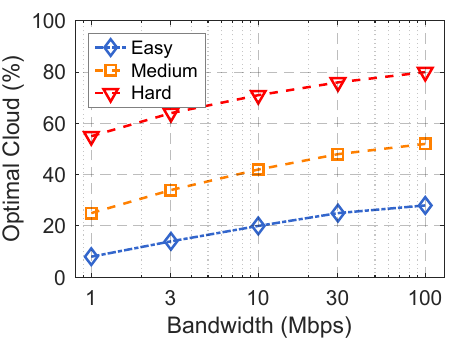}
\caption{Escalation vs.\ bandwidth.}
\label{fig:netcost-a}
\end{subfigure}
\hfill
\begin{subfigure}[t]{0.48\columnwidth}
\centering
\includegraphics[width=\columnwidth]{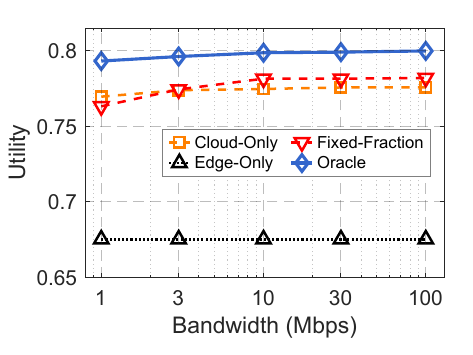}
\caption{Utility vs.\ bandwidth.}
\label{fig:netcost-b}
\end{subfigure}
\caption{Network cost reshapes the optimal stopping point.}
\label{fig:netcost}
\end{figure}

Fig.~\ref{fig:netcost} shows both effects on GSM8K problems binned into easy, medium, and hard groups. The left panel plots each difficulty group's utility-maximizing escalation fraction against bandwidth. This fraction rises by about 20 to 30 points over the 1--100~Mbps range. When bandwidth is scarce, asking is expensive and the model should think longer before paying for it. In the right panel, a single escalation fraction tuned for one bandwidth is beaten at the others, and no fixed policy tracks the achievable optimum (Oracle). The gap is widest at 1~Mbps, where on-device deployments spend much of their time~\cite{Wu2025WASA}.

\noindent\textbf{Opportunities of bandwidth-aware stopping.}
Bandwidth must therefore be an input to the stopping rule itself, not a constraint checked afterward. The next section makes this precise by pairing a velocity threshold $\bar{v}^*(t)$ with a network-priced escalation bar $H^*(b)$.

%% file: sections/system_design.tex
\section{NetStop Design}
\label{sec:design}

\begin{figure*}[t]
\centering
\includegraphics[width=0.95\textwidth]{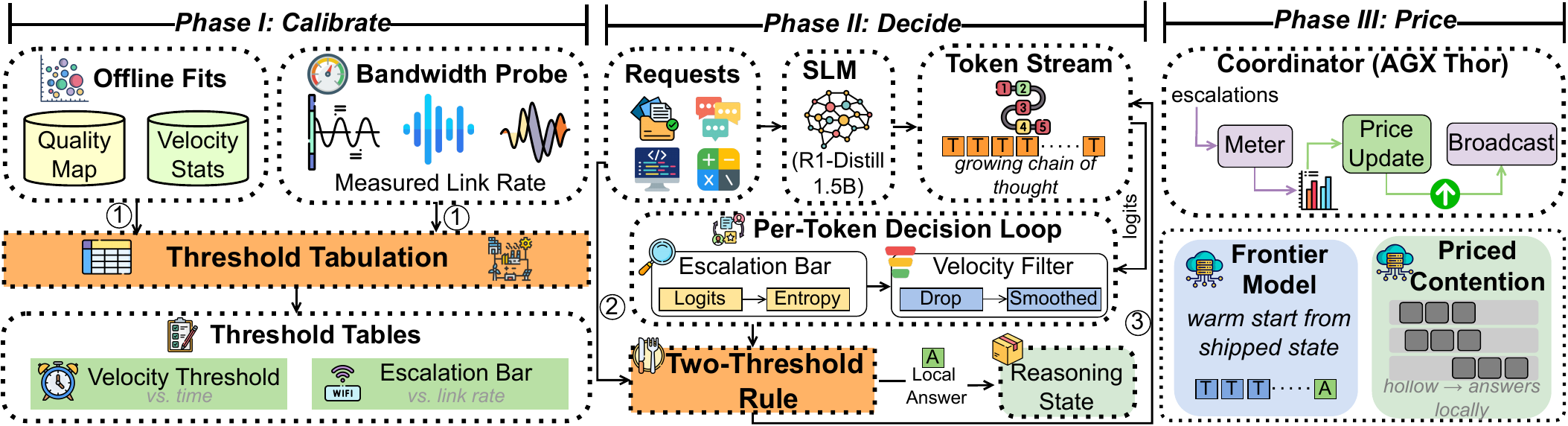}
\caption{\name overview. Phase I tabulates the two thresholds, Phase II decides after
every token on the edge, and Phase III prices the shared link under contention.}
\label{fig:arch}
\end{figure*}

\subsection{System Overview and Optimization Problem}
\label{subsec:arch}

\name runs as three cooperating agents~\cite{Wu2023MPE,Ding2026TAAS}. An edge agent on each Jetson node runs the small
reasoning model and, after every decoded token, decides whether to keep thinking, stop, or
escalate. A cloud agent completes escalated requests with the frontier model. A coordinator
prices the shared uplink when several requests contend for it.

Fig.~\ref{fig:arch} shows how these roles form the calibrate, decide, and price phases that
structure the rest of this section. The offline quality and velocity fits, together with the
measured link rate, enter threshold tabulation (\ding{172}) and yield two tables, a velocity
threshold indexed by elapsed steps and an escalation bar indexed by bandwidth. Both tables ship
to every edge agent and parameterize its two-threshold rule (\ding{173}). As the chain of
thought grows, the per-token loop turns the logits of each new token into a step entropy and a
smoothed velocity and tests them against the rule, which keeps thinking, returns the local
answer, or packages the reasoning state for the frontier model (\ding{174}). Escalations then
pass through the coordinator, whose updated price feeds back into every bar.

A request starts at an edge agent, which generates a chain of thought one token at a time;
one \emph{step} is one decoded token. At each step the agent updates the information velocity
$\bar{v}_t$ and consults its stopping rule. It keeps thinking while the rule says continue,
returns the local answer on stop, and on escalate sends the \emph{reasoning state}, the
question and partial chain of thought so far (about $20$ kilobytes), up the link for the
frontier model to re-encode and finish.

Formally, after step $t$ the edge observes the smoothed information
velocity $\bar{v}_t$ and the bandwidth $B(t)$, which form the filtration
$\mathcal{F}_t=\sigma(\bar{v}_1,\dots,\bar{v}_t,B(1),\dots,B(t))$. The agent chooses a
stopping step $T$ and a terminal action $o\in\{0,1\}$, where $o=1$ escalates to the frontier
model and $o=0$ answers locally, to maximize answer quality net of compute and communication cost:
\small
\begin{equation}
\begin{aligned}
\max_{T\in\mathcal{T},\,o\in\{0,1\}}\quad
& \mathbb{E}\!\left[\,\alpha\,\hat{Q}_T(o)-\gamma c\,T
-\beta\,o\,\tau(B(T))\ \middle|\ \mathcal{F}_0\right] \\[2pt]
\text{s.t.}\quad & T\le T_{\max}, \\
& \sum_i o^{(i)}\kappa\le B\Delta,\qquad \sum_i o^{(i)}\le C_{\max}.
\end{aligned}
\label{eq:obj}
\end{equation}
\normalsize
Here $\mathcal{T}$ is the set of $\mathcal{F}_t$-stopping times; the last two constraints cap
the shared uplink over a scheduling slot of length $\Delta$ and the cloud concurrency across
concurrent requests $i$, with $B$ the link bandwidth over the slot. They bind only under
contention, where the coordinator of Sec.~\ref{subsec:coord} enforces them. The quality term $\hat{Q}_T(o)$ is the
expected answer quality under action $o$, $c$ is the per-step compute time, $\kappa$ is the
per-escalation link traffic (state up, answer back), and $\tau(b)$ is the measured escalation time at bandwidth $b$. The
weights $\alpha,\beta,\gamma$ trade
quality against latency and are fixed once per deployment. Table~\ref{tab:notation} lists every symbol. Eq.~\eqref{eq:obj}
is an optimal-stopping problem under a partially observed, time-varying network~\cite{Huang2021TII}. Its solution
has a simple two-threshold form (Proposition~\ref{thm:stopping}), which the rest of this section
turns into an algorithm.

\begin{table}[t]
\centering
\setlength{\tabcolsep}{4pt}
\renewcommand\arraystretch{1.15}
\caption{Notation used in \name.}
\label{tab:notation}
\begin{tabular}{>{\RaggedRight}p{1.42cm}p{5.75cm}}
\Xhline{1.2pt}
\rowcolor{CadetBlue!20}
\textbf{Symbol} & \textbf{Meaning} \\
\Xhline{1.2pt}
\rowcolor{CadetBlue!12}\multicolumn{2}{l}{\textbf{Device / network}} \\
$B(t)$ & link bandwidth at step $t$ \\
\rowcolor{gray!8}$\kappa$ & escalation link traffic per request (round trip) \\
$\tau(b)$ & measured escalation time at bandwidth $b$ \\
\rowcolor{gray!8}$C_{\max}$ & cloud concurrency capacity \\
\rowcolor{CadetBlue!12}\multicolumn{2}{l}{\textbf{Model}} \\
$H_t$ & step entropy \\
\rowcolor{gray!8}$q_{\max},\eta$ & quality ceiling and growth rate \\
$\rho,\sigma^2$ & AR(1) coefficient and innovation variance of $v_t$ \\
\rowcolor{CadetBlue!12}\multicolumn{2}{l}{\textbf{Algorithm}} \\
$v_t,\bar{v}_t$ & raw and EWMA-smoothed velocity \\
\rowcolor{gray!8}$\Omega(t)$ & option value of continued thinking \\
$\bar{v}^*(t)$ & velocity stopping threshold \\
\rowcolor{gray!8}$H^*_0,H^*(b)$ & convergence split and network-priced escalation bar \\
$g$ & calibrated entropy-to-quality-gain map \\
\rowcolor{gray!8}$\mathcal{F}_t,\phi,w$ & filtration, EWMA factor, patience window \\
$\alpha,\beta,\gamma$ & quality / comm.\ / compute weights \\
\rowcolor{gray!8}$\lambda,\mu$ & link and cloud-concurrency prices \\
$T_{\max},c$ & step budget and per-step compute time \\
\Xhline{1.2pt}
\end{tabular}
\end{table}

\subsection{Information Velocity and Network-Penalized Threshold}
\label{subsec:threshold}

At each step, the model outputs a distribution $\{p_i\}$ over the vocabulary, with step
entropy $H_t=-\sum_i p_i\log p_i$. We track how fast this entropy falls,
$v_t=H_{t-1}-H_t$, and smooth it with an exponentially weighted moving average (EWMA) to
obtain the information velocity
\begin{equation}
\bar{v}_t=\phi\,\bar{v}_{t-1}+(1-\phi)\,v_t
=(1-\phi)\sum_{k=0}^{t-1}\phi^{k}\,v_{t-k},
\label{eq:ewma}
\end{equation}
where $\phi\in[0,1)$ is the smoothing factor. The unrolled form shows that $\bar{v}_t$ is a
geometrically weighted average of past velocities with effective memory $1/(1-\phi)$ steps,
long enough to suppress token-level noise but short enough to register a real stall. We set
$\phi=\hat{\rho}$, the online AR(1) estimate of Algorithm~\ref{alg:netstop}, matching the
filter's memory to the correlation length of $v_t$.

Because a faster entropy drop signals faster quality improvement, we treat $\bar{v}_t$ as the
per-step proxy for the marginal expected quality gain, with the fixed nats-to-quality conversion
absorbed into $\alpha$, so one more step is worth about $\alpha\bar{v}_t$ in utility. Eq.~\eqref{eq:obj} can then be solved by dynamic programming~\cite{Wu2023ACCESS}. Let
$V_t$ be the optimal expected utility-to-go at step $t$, given $\mathcal{F}_t$. It satisfies the optimal-stopping (Snell)
recursion, which compares the value of acting now with the value of one more reasoning step:
\begin{equation}
\begin{aligned}
V_t = \max\Bigl\{\,
&\underbrace{\max_{o\in\{0,1\}}\!\bigl[\alpha\hat{Q}_t(o)-\beta o\,\tau(B(t))\bigr]}_{\text{stop or escalate now}},\\[3pt]
&\underbrace{-\gamma c+\mathbb{E}\!\left[V_{t+1}\mid\mathcal{F}_t\right]}_{\text{think one more step}}
\,\Bigr\}.
\end{aligned}
\label{eq:bellman}
\end{equation}
The continuation branch preserves the option to stop later with better information, so the
free boundary of this recursion is not a fixed velocity. Solving it
(Proposition~\ref{thm:stopping}) splits the rule into two thresholds, one for when the model
acts and one for who produces the answer:
\begin{equation}
\bar{v}^*(t)=\frac{\gamma c}{\alpha}-\Omega(t),
\qquad
H^*(b)=g^{-1}\!\Bigl(\frac{\beta\,\tau(b)}{\alpha}\Bigr),
\label{eq:threshold}
\end{equation}
where $g$ is the calibrated monotone map from the step entropy to the frontier model's expected
quality gain $\hat{Q}_t(1)-\hat{Q}_t(0)$ over the local answer. The model acts once
$\bar{v}_t$ falls to $\bar{v}^*(t)$. The compute term $\gamma c/\alpha$ charges one
thinking step, and the option value $\Omega(t)=\frac{\sigma^2}{2\alpha\eta}e^{-\eta t}$
credits the expected benefit of waiting and decays as the model nears its quality ceiling.
The network enters the second threshold. Escalation pays only if the frontier model's gain
covers the communication cost, $\alpha\,g(H_t)\ge\beta\,\tau(b)$, so the escalation bar $H^*(b)$
rises as bandwidth falls. The velocity threshold is bandwidth-free. The time $\tau(b)$ is paid whenever the request
eventually escalates, so it cancels from the choice of when and prices only who answers. A
slower link therefore makes escalation rarer and local thinking longer, never shorter.

Because one threshold depends only on $t$ and the other only on $b$, we tabulate
$\bar{v}^*(t)$ over the step budget and $H^*(b)$ over a bandwidth grid $\mathcal{B}$ by evaluating
Eq.~\eqref{eq:threshold}, an $O(|\mathcal{B}|+T_{\max})$ precompute whose two arrays ship
with the model.\footnote{The quality law $q_{\max},\eta$, the gain map $g$, and the split
$H^*_0$ are fit once offline on a labeled profiling set held out from the evaluation data;
$\hat{\rho},\hat{\sigma}^2$ are tracked online from one-step innovations and re-tabulate the
thresholds on drift in about $5$\,ms.
All offline parameters are reused unchanged on the second model and on MATH and MMLU
(Sec.~\ref{sec:evaluation}).}
We measure $\tau(b)$ on the testbed~\cite{Huang2018TCC} rather than assume the idealized $\kappa/b$; it is the
wall-clock escalation time, set by the transport and API round trip at high bandwidth and by
the transfer of the reasoning state at low bandwidth. On our link it rises from $0.16$\,s at
$100$\,Mbps to $1.61$\,s at $1$\,Mbps (Table~\ref{tab:jetsonbw}), an order-of-magnitude shift
in the gain the bar demands that no fixed rule can track.

\subsection{Online Decision with a 2D Stopping Region}
\label{subsec:region}

The two thresholds induce a region in the $(\bar{v}_t,H_t)$ plane. The model keeps thinking
while $\bar{v}_t\ge\bar{v}^*(t)$; once it falls below, the step entropy picks the terminal
action between two splits. Entropy at or below the convergence split $H^*_0$ means the model has converged and
answers locally (\textsc{Stop}); entropy at or above the escalation bar $H^*(B(t))$ means it has
stalled while uncertain and the frontier model's gain covers the link (\textsc{Escalate}).
Between the splits the trace has stalled but the link is too slow for asking to pay, so the
model keeps thinking until the entropy reaches either split or the bandwidth recovers. We call
this band the \emph{patience band}. It is how a slow link lengthens local thinking. At
$100$\,Mbps the splits nearly coincide and every stall acts at once; at $1$\,Mbps the band
widens and uncertain traces hold on. The
split $H^*_0$ is calibrated offline as the entropy that best separates traces the on-device
model answers correctly from those that need the frontier model.
The \textsc{Decide} block of Algorithm~\ref{alg:netstop} carries out this rule, testing
$\bar{v}_t$ against the table that \textsc{Calibrate} builds from Eq.~\eqref{eq:threshold}
and branching on $H_t$ once the drop is sustained. Because a single dip of $\bar{v}_t$ can
precede a late breakthrough, it acts only after the velocity stays low for $w$ consecutive
steps (default $w=3$) and resets on any rebound~\cite{Ding2026ARXIVSymptoms}. Each decision costs $0.42$\,ms, an entropy
from a top-$100$ softmax plus the EWMA and two table lookups, under $2\%$ of the $25$\,ms
per-token budget on Jetson AGX Orin.

\begin{algorithm}[t]
\caption{\name Online Decision and Priced Coordination
(\colorbox{phaseI}{Calibrate}, \colorbox{phaseII}{Decide}, and
\colorbox{phaseIII}{Price})}
\label{alg:netstop}
\textbf{Input:} weights $\alpha,\beta,\gamma$; step time $c$; fits
$\eta,\hat{\rho},\hat{\sigma}^2$; gain map $g$; measured $\tau(\cdot)$; split
$H^*_0$; window $w$; budget $T_{\max}$; slot $\Delta$; gains $\delta,\zeta$\\
\textbf{Output:} terminal action in $\{\textsc{Stop},\textsc{Escalate}\}$ per
request
\begin{algorithmic}[1]
\STATE $\lambda,\mu\gets 0$;\quad $s,\bar{v}_0\gets 0$ per request
\STATE \textit{Phase I: Calibrate} \Comment{on warmup, new prices, or drift}
\colorbox{phaseI}{
\parbox{0.82\columnwidth}{
\STATE $\bar{v}^*(t)\gets\gamma c/\alpha-\tfrac{\hat{\sigma}^2}{2\alpha\eta}\,e^{-\eta t}$ for all $t\le T_{\max}$
\STATE $H^*(b)\gets g^{-1}\!\bigl(((\beta+\lambda)\,\tau(b)+\mu)/\alpha\bigr)$ for all $b\in\mathcal{B}$
}}

\STATE \textit{Phase II: Decide} \Comment{edge agent, every token}
\colorbox{phaseII}{
\parbox{0.82\columnwidth}{
\FOR{$t\gets 1,2,\dots$}
\STATE $H_t\gets-\sum_j p_j\log p_j$;\quad $v_t\gets H_{t-1}-H_t$
\STATE $\bar{v}_t\gets\phi\,\bar{v}_{t-1}+(1-\phi)\,v_t$,\ $\phi=\hat{\rho}$
\STATE $e_t\gets v_t-\hat{\rho}\,v_{t-1}$;\quad $\hat{\rho}\gets\hat{\rho}+\zeta\,e_t v_{t-1}$
\STATE $\hat{\sigma}^2\gets\phi\,\hat{\sigma}^2+(1-\phi)\,e_t^2$
\STATE \textbf{if} $\bar{v}_t\ge\bar{v}^*(t)$ \textbf{then} $s\gets 0$ \textbf{else} $s\gets s+1$
\IF{$s\ge w$ \OR $t=T_{\max}$}
\STATE \textbf{if} $H_t\le H^*_0$ \textbf{then return} \textsc{Stop}
\STATE \textbf{if} $H_t\ge H^*(B(t))$ \textbf{then return} \textsc{Escalate}
\STATE \textbf{if} $t=T_{\max}$ \textbf{then return} \textsc{Stop}
\STATE otherwise keep thinking \Comment{patience band}
\ENDIF
\ENDFOR
}}

\STATE \textit{Phase III: Price} \Comment{gateway, every slot $\Delta$}
\colorbox{phaseIII}{
\parbox{0.82\columnwidth}{
\STATE $D\gets\sum_{i\in\mathcal{R}} o^{(i)}\kappa$
\STATE $\lambda\gets\bigl[\lambda+\delta\,(D/\Delta-B)\bigr]_+$
\STATE $\mu\gets\bigl[\mu+\delta\,\bigl(\textstyle\sum_i o^{(i)}-C_{\max}\bigr)\bigr]_+$
\STATE broadcast $(\lambda,\mu)$; on drift refit $\hat{\rho},\hat{\sigma}^2$, rerun Phase~I
}}
\end{algorithmic}
\end{algorithm}

\subsection{Coordinating Concurrent Reasoners via Shadow Prices}
\label{subsec:coord}

When several reasoners share one uplink~\cite{Huang2018TVT,Xing2025ACR}, their escalation decisions are coupled through the
last two constraints of Eq.~\eqref{eq:obj}. We decouple them by dual decomposition. Relaxing
the link and concurrency constraints with prices $\lambda,\mu\ge0$ lets each request solve
its single-request problem with $\beta+\lambda$ in place of $\beta$ and a surcharge $\mu$ on
escalation, so the bar rises to $H^*(b)=g^{-1}\bigl(((\beta+\lambda)\,\tau(b)+\mu)/\alpha\bigr)$
and each decision is a best response to the posted prices. The \textsc{Price} block of
Algorithm~\ref{alg:netstop} updates both prices by projected subgradient ascent, raising them
while escalation demand exceeds the link or the cloud concurrency, so reasoners respond to
congestion by thinking more instead of transmitting more. Deciding, pricing, and the
drift-triggered refit of $\hat{\rho},\hat{\sigma}^2$ run on three nested timescales, each
seeing the layer above it as quasi-static. For example, with ten requests contending for a
link that sustains four concurrent escalations, $\lambda$ climbs until the six lowest-value
requests fall back to local answers.

%% file: sections/theory.tex
\section{Theoretical Analysis}
\label{sec:theory}

We analyze the stopping rule as an optimal-stopping problem over the filtration $\mathcal{F}_t$
of Sec.~\ref{subsec:arch}, seeking a structural characterization of the optimal policy rather
than tight regret bounds. One proposition captures how the network cost reshapes the decision.
The optimal policy pairs a bandwidth-free velocity threshold that sets when the model acts with
a network-priced entropy bar that sets who produces the answer. The assumptions are idealized
and the closed form is first-order; the derivation is in Appendix~\ref{app:snell}.

\begin{assumption}[Idealized dynamics]\label{asm:model}
The raw velocity follows an AR(1) process $v_t=\rho\,v_{t-1}+\varepsilon_t$ with
$\varepsilon_t\sim\mathcal{N}(0,\sigma^2)$ i.i.d.\ and $\rho\in(0,1)$; the bandwidth $\{B(t)\}$
is a finite-state Markov chain with transition matrix $P$ and bounded per-step compute time $c$
and escalation traffic $\kappa$; and expected answer quality follows the concave law
$\hat{Q}_t=q_{\max}(1-e^{-\eta t})$ with ceiling $q_{\max}\in(0,1]$ and rate $\eta>0$.
\end{assumption}

\begin{proposition}[Network-priced stopping rule]\label{thm:stopping}
Under Assumption~\ref{asm:model}, the optimal policy is a threshold pair. The edge acts at
\begin{equation}
T^{*}=\inf\bigl\{\,t\ge 1:\ \bar{v}_t<\bar{v}^{*}(t),\ H_t\notin\bigl(H^{*}_0,H^{*}(B(t))\bigr)\,\bigr\},
\label{eq:opt-stop}
\end{equation}
escalating iff $H_{T^*}\ge H^{*}(B(T^*))$, where $\bar{v}^{*}(t)$ is the free boundary of a
Snell envelope. Under steady-state bandwidth $B(t)\equiv b$ the pair equals the closed form of
Eq.~\eqref{eq:threshold}, where the communication cost enters only the escalation bar $H^{*}(b)$ and
the option value $\Omega(t)=\frac{\sigma^2}{2\alpha\eta}e^{-\eta t}$ decays as the model nears
its quality ceiling.
\end{proposition}

\begin{proof}[Proof sketch]
The information velocity is adapted and integrable, so the value function obeys the Snell
recursion \eqref{eq:bellman}, and the optimal policy stops on first entry into a stopping
region. The communication time $\tau(b)$ is paid on every path that terminates in the cloud,
now or later, so it cancels from the timing comparison and survives only in the terminal-action
margin $\alpha g(H_t)-\beta\tau(b)$, which gives the bar $H^{*}(b)$. Approximating $\bar{v}_t$
as itself AR(1) and reading the smooth-pasting condition in discrete time reduces the waiting
term to $\Omega(t)$, accurate to first order when the innovation variance $\sigma^2$ is small;
Appendix~\ref{app:snell} gives the full derivation.
\end{proof}

The pair has a direct consequence. A positive communication cost makes escalation rarer, not
thinking shorter. As $\tau(b)$ grows the bar $H^{*}(b)$ rises, so more stalled traces fall in
the patience band $(H^{*}_0,H^{*}(b))$ and keep thinking locally rather than pay the link;
both effects shrink toward the fixed transport overhead as $b$ grows. The fitted
$\hat{\rho}\in[0.78,0.85]$ on GSM8K supports the AR(1) idealization, and the online parameter
estimates and the dual coordinator converge at the standard $O(1/\sqrt{n})$ rate~\cite{Fang2025TON} on the relaxed
problem, with a bounded rounding gap for the integral escalation decisions.

%% file: sections/implementation.tex
\section{Implementation}
\label{sec:implementation}

\begin{figure}[t]
\centering
\includegraphics[width=\columnwidth]{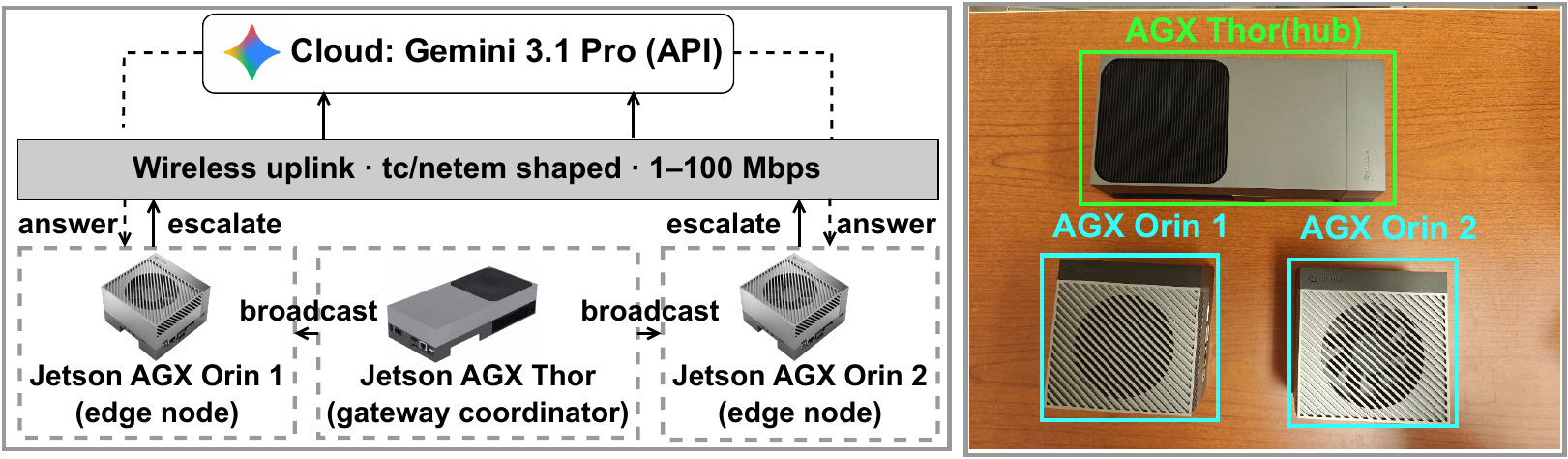}
\caption{Topology (left) and devices (right) of the \name testbed.}
\label{fig:testbed}
\end{figure}

We implement \name as a decode-loop hook in the edge model plus a small coordinator process. Both reuse the existing model runtime and require no retraining~\cite{Wu2026ARXIVWeights,Wu2026ARXIVCrystalMem,Wu2026NEURIPSWS,Wu2026ARXIVInvalidation}. Each of the two edge nodes is an NVIDIA Jetson AGX Orin 64\,GB running DeepSeek-R1-Distill-Qwen-1.5B at INT4 with AWQ. A third Jetson, an AGX Thor with a Blackwell GPU and 128\,GB of memory, acts as the edge gateway (Fig.~\ref{fig:testbed}). The cloud agent is Gemini~3.1~Pro behind its API. The link is shaped to $1$, $3$, $10$, $30$, and $100$\,Mbps with \texttt{tc/netem}. The threshold tables $\bar{v}^{*}(t)$ and $H^{*}(b)$ are evaluated once from Eq.~\eqref{eq:threshold} and shipped to each Jetson as two few-kilobyte arrays; the quality parameters are fitted during a short warmup and refreshed in the background.

At run time, the hook in Algorithm~\ref{alg:netstop} reuses the next-token distribution already produced by the model and runs in parallel with generation, outside the critical path. The current bandwidth $B(t)$ is read from the transport-layer send rate, so no probing traffic is needed~\cite{Ding2026ARXIVDeletion}. When the rule returns \textsc{Escalate}, the edge agent sends the reasoning state to the cloud over gRPC on TCP; the frontier model re-encodes the prefix and streams its answer back as roughly $160$\,KB of token-framed JSON. The measured escalation time $\tau(b)$ includes this full round trip.

The coordinator loop in Algorithm~\ref{alg:netstop} runs on the Jetson AGX Thor gateway. Once per slot, it broadcasts the prices $\lambda,\mu$ to active nodes and updates them from measured escalation demand. Since the prices enter each node only through the escalation bar, the coordinator keeps no per-request state~\cite{Pan2023SCIS}.

%% file: sections/evaluation.tex
\section{Evaluation}
\label{sec:evaluation}

\subsection{Experimental Setup}

We use a $282$-question stratified subset of GSM8K~\cite{Cobbe2021ARXIV}, with MATH and MMLU for generalization. The edge model is DeepSeek-R1-Distill-Qwen-1.5B quantized to INT4 with AWQ, running on two Jetson AGX Orin 64\,GB nodes with a Jetson AGX Thor as the edge gateway. The cloud model is Gemini~3.1~Pro. A second edge model, Qwen2.5-1.5B, and a stronger $7$B distill are used in robustness studies. The shared link is shaped to $1$, $3$, $10$, $30$, and $100$\,Mbps with \texttt{tc/netem}. We compare three reference bounds (Cloud-Only, Edge-Only, Fixed-Budget), four published efficient-reasoning methods (HALT-CoT, DEER, Plan-and-Budget, Step-Entropy), and an Upfront-Router steelman that commits each question to a model before reasoning begins. Metrics are answer accuracy, end-to-end latency, cloud-usage fraction $p_c$, generated tokens, and utility $u=\mathrm{acc}-0.15\,p_c-0.003\,\ell$, the deployment instance of Eq.~\eqref{eq:obj} with $\alpha{=}1$; the time weight $0.003$ applies to every second of $\ell$, compute ($\gamma$) and transmission ($\beta$) alike; $0.15\,p_c$ charges each escalation at the frontier model's metered API price expressed in accuracy points. All numbers are averaged over six seeds. We bin questions into difficulty levels L1 (easiest) to L5 (hardest) using the edge model's solve rate on the held-out profiling set.

\subsection{Main Results}

Table~\ref{tab:main} reports accuracy, cloud usage, and utility on GSM8K at three bandwidth regimes. Among the competitive methods, \name has the highest accuracy and utility at every bandwidth. Its utility also exceeds the Cloud-Only reference everywhere, by $0.012$ to $0.015$, while staying about $5$ points below the cloud accuracy ceiling at $58\%$ cloud usage. \name wins in all six seeds at every bandwidth.

\begin{figure*}[t]
\centering
\includegraphics[width=0.46\textwidth]{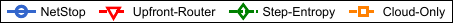}\\[2pt]
\begin{subfigure}[t]{0.32\textwidth}\centering\includegraphics[width=\linewidth]{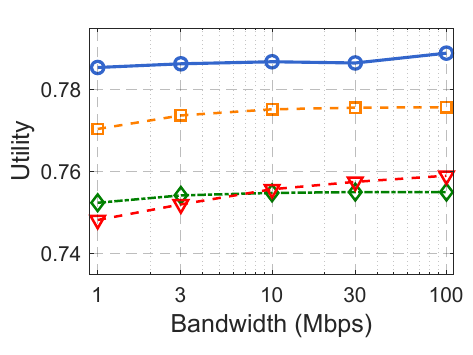}\caption{Utility vs.\ bandwidth}\label{fig:router-a}\end{subfigure}\hfill
\begin{subfigure}[t]{0.32\textwidth}\centering\includegraphics[width=\linewidth]{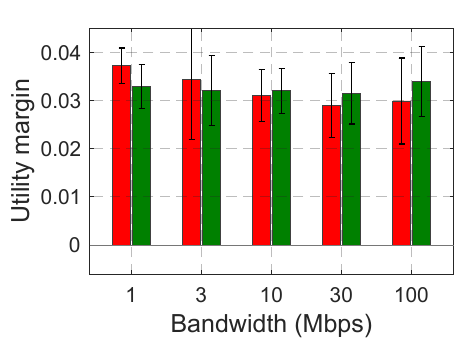}\caption{\name utility margin}\label{fig:router-b}\end{subfigure}\hfill
\begin{subfigure}[t]{0.32\textwidth}\centering\includegraphics[width=\linewidth]{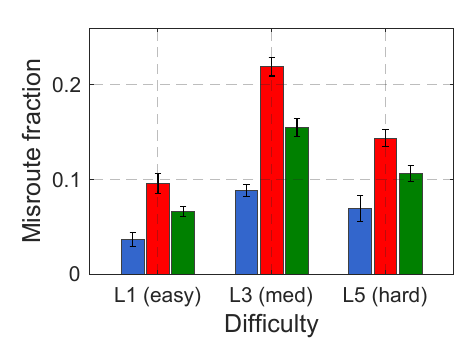}\caption{Misroute fraction}\label{fig:router-c}\end{subfigure}
\caption{\name versus the Upfront-Router steelman on GSM8K ($6$ seeds; error bars are std). (a)~Utility vs.\ bandwidth. (b)~\name's margin over the Upfront-Router (red) and over Step-Entropy (green). (c)~Misroute fraction by difficulty.}
\label{fig:router}
\end{figure*}

The four published efficient-reasoning baselines~\cite{Laaouach2025ICML,Yang2025ARXIVb,Lin2026ICLR,Li2026ICLR} run their published stopping signals unchanged and escalate a stopped question when its answer confidence falls below a fixed threshold fitted on the profiling set, so their accuracy and cloud usage stay flat across bandwidth; HALT-CoT, for example, hands $60\%$ of questions to the cloud at every bandwidth. In contrast, \name's cloud usage rises from $54\%$ to $60\%$ as the link speeds up, in the direction Proposition~\ref{thm:stopping} predicts. At $10$\,Mbps, \name improves utility over the four baselines by $0.032$ (over the strongest, Step-Entropy) to $0.049$. Neither answer entropy nor step entropy accounts for the network. The Upfront-Router steelman is the strongest router, and \name beats it as well, especially when bandwidth is scarce (Fig.~\ref{fig:router}). \name is also difficulty-adaptive. It answers $77\%$ of easy questions on the edge, but only $18\%$ of the hardest questions.

\input{tables/tab_main}

The Upfront-Router scores difficulty with a predictor fitted on the same profiling set, tunes its routing threshold per bandwidth, and commits each question before reasoning starts. Fig.~\ref{fig:router} shows why this early commitment is costly. \name leads on utility at every bandwidth (Fig.~\ref{fig:router-a}), and its margin grows from $0.030$ at $100$\,Mbps to $0.037$ at $1$\,Mbps (Fig.~\ref{fig:router-b}). A wrong commitment is cheap when the link is fast and expensive when it is slow, and only \name can start locally and escalate once the velocity signal shows that the question needs the cloud. The gap is a routing-error effect. The Upfront-Router misroutes $22\%$ of medium-difficulty questions, compared with $9\%$ for \name (Fig.~\ref{fig:router-c}), because difficulty is hardest to judge before the reasoning trace unfolds.

\subsection{Ablation Study}

Table~\ref{tab:ablation} removes each component of \name in turn. We report utility because a bandwidth-blind variant can keep accuracy but pay in latency. The option value $\Omega(t)$ matters most on average. Dropping it, so the edge stops on a static velocity threshold, costs $0.010$ utility because the edge stops before late breakthroughs. Replacing the network-priced bar $H^*(b)$ with a single global split costs $0.014$ at $1$\,Mbps but only $0.003$ at $100$\,Mbps. This five-fold spread confirms that the network term matters most when bandwidth is scarce. Collapsing the $2$D region to a velocity-only rule costs $0.008$. Removing the patience band reduces \name to a velocity stopper followed by a bandwidth-tuned router; this pipeline costs $0.013$ at $1$\,Mbps but only $0.001$ at $100$\,Mbps, where the splits nearly coincide and the band is empty.

\input{tables/tab_ablation}

\subsection{Multi-Request Coordination}

\begin{figure}[t]
\centering
\begin{subfigure}[t]{0.49\columnwidth}
\centering
\includegraphics[width=\columnwidth]{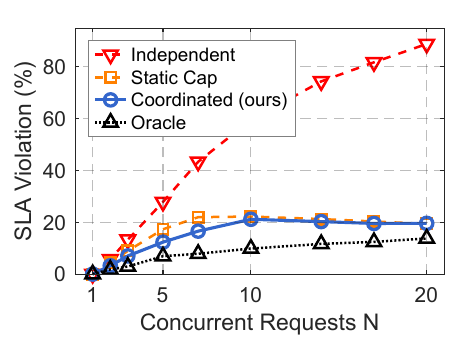}
\caption{SLA violation rate.}
\label{fig:multireq-a}
\end{subfigure}
\hfill
\begin{subfigure}[t]{0.49\columnwidth}
\centering
\includegraphics[width=\columnwidth]{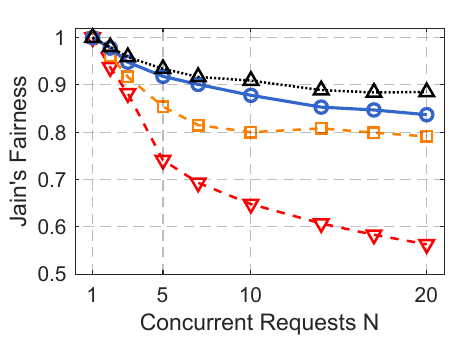}
\caption{Jain's fairness.}
\label{fig:multireq-b}
\end{subfigure}
\caption{Multi-request coordination on a shared uplink as concurrency $N$ grows.}
\label{fig:multireq}
\end{figure}

Fig.~\ref{fig:multireq} stresses the testbed uplink with $N$ trace-driven requests replayed through the coordinator (deadline $15$\,s per request, $10$\,Mbps link, slot $\Delta{=}1$\,s). Without coordination, escalation demand outruns the link. The service-level agreement (SLA) violation rate rises to $87.7\%$ and Jain's fairness falls to $0.56$ at $N{=}20$. The priced coordinator holds violations near $20\%$ and fairness above $0.83$, close to the centralized Oracle, because the bandwidth price makes low-value requests think locally rather than contend for the link. A static admission cap of $C_{\max}{=}4$ matches this behavior when requests are similar, so the price matters most when request values differ. With heterogeneous value, the priced coordinator serves $90\%$ of high-value requests, compared with $66\%$ under the cap, and raises utility from $0.74$ to $0.77$.

\subsection{End-to-End Efficiency on the Testbed}

\begin{figure}[t]
\centering
\includegraphics[width=0.66\columnwidth]{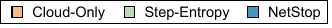}\\[0pt]
\begin{subfigure}[t]{0.49\columnwidth}
\centering
\includegraphics[width=\columnwidth]{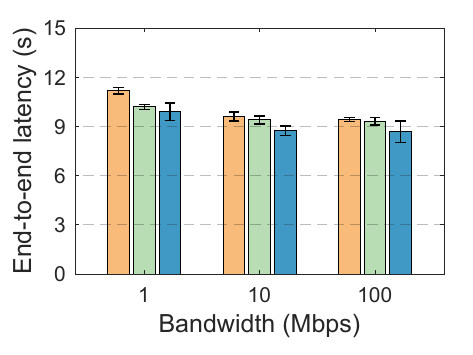}
\caption{End-to-end latency.}
\label{fig:breakdown-a}
\end{subfigure}
\hfill
\begin{subfigure}[t]{0.49\columnwidth}
\centering
\includegraphics[width=\columnwidth]{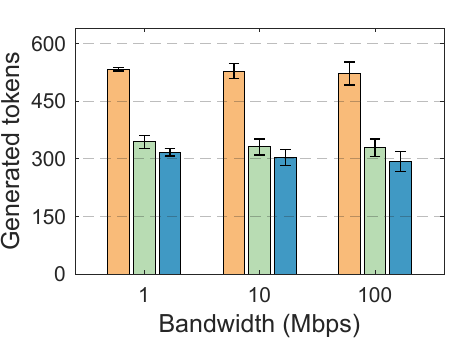}
\caption{Generated tokens.}
\label{fig:breakdown-b}
\end{subfigure}
\caption{End-to-end efficiency on the Jetson testbed ($6$ seeds; error bars are std).}
\label{fig:breakdown}
\end{figure}

Fig.~\ref{fig:breakdown-a} reports end-to-end latency on the Jetson testbed of Sec.~\ref{sec:implementation}. \name has the lowest latency at every bandwidth, from $9.9$\,s at $1$\,Mbps to $8.7$\,s at $100$\,Mbps. Locally answered questions skip the uplink entirely, and escalated questions give the cloud a warm prefix, so the frontier model finishes the chain rather than restarting it. Even at $100$\,Mbps, where the uplink is nearly free, Cloud-Only remains $0.8$\,s slower because the full chain must be generated in the cloud. Methods that never escalate, Edge-Only and Fixed-Budget, take about $34$\,s, or $3.9\times$ \name, because the weaker on-device model must produce the entire reasoning chain.

Fig.~\ref{fig:breakdown-b} shows that \name also generates the fewest tokens, $293$ to $317$, compared with Step-Entropy's $329$ to $344$ and Cloud-Only's $\sim\!530$. Velocity-driven stopping cuts overthinking before it reaches the cloud. The count falls as bandwidth grows because, on a slow link, the rule keeps uncertain traces reasoning locally for longer. The decision overhead is $0.42$\,ms per token against the $25$\,ms needed to generate one, a $1.68\%$ overhead that overlaps with generation. Table~\ref{tab:jetson} gives the full per-stage decomposition. At $10$\,Mbps, a \name request spends $4.4$\,s in edge compute, $0.3$\,s on the uplink, and $3.7$\,s in the cloud. A millisecond-scale decision changes where seconds of compute are spent. Table~\ref{tab:jetsonbw} traces the same decomposition across bandwidth. Only the communication term contracts as the link speeds up. When \name escalates, it ships the model's partial chain of thought as a text prefix~\cite{Wu2026ARXIVREBASE,Fang2025ARXIV}. This warm start cuts cloud tokens by $16.9\%$ and raises accuracy by $3.1$ points over asking the same escalated questions from scratch.

\input{tables/tab_jetson}
\input{tables/tab_jetsonbw}

\subsection{Generalization and Robustness}

Table~\ref{tab:generalize} repeats the comparison on a different edge model, Qwen2.5-1.5B, across GSM8K, the harder MATH benchmark, and the broader MMLU benchmark. \name has the highest accuracy and utility on all three. It improves utility over the strongest published baseline, Step-Entropy, by $0.022$ on GSM8K, $0.031$ on MATH, and $0.021$ on MMLU, with the Upfront-Router steelman as the runner-up on every benchmark. The lead is widest on MATH, where problems are hardest and knowing when to keep thinking matters most. The velocity signal and the network-priced bar therefore transfer across models and task difficulty.

\input{tables/tab_generalize}

A natural concern is that the weak $1.5$B edge model leaves too much room for \name to help. Table~\ref{tab:edge7b} repeats the comparison with a $7$B distill on the same Orin nodes, raising the local floor to $81\%$ and narrowing the gap to the frontier model to $14$ points. \name still has the highest utility at every bandwidth, now by a wider margin, and its cloud usage falls to $36$--$41\%$. With a stronger edge, the same rule simply sends fewer requests to the cloud.

\input{tables/tab_edge7b}

Under time-varying traces that switch among the five bandwidth regimes, and on a real Verizon-LTE trace from Mahimahi~\cite{Netravali2015ATC}, \name reaches $0.776$ to $0.779$ utility. This is within $1\%$ of a clairvoyant Oracle that sees the whole trace in advance and $0.010$ to $0.013$ above a fixed-threshold rule, because \name re-reads the current bandwidth at every step. Sweeping each of the four hyperparameters from half to twice its default keeps accuracy within about two points.

Two claims hold for any cloud weight. On the accuracy-cost plane, \name Pareto-dominates the competitive baselines, reaching $86$ to $90\%$ accuracy at $41$ to $67\%$ cloud usage. Under a shared link, cloud cost is also the SLA pressure shown in Fig.~\ref{fig:multireq}, not only a scalar penalty. \name leads on scalar utility for every weight at or above our default. Below that weight, escalating everything is the correct policy, and \name converges to it.

%% file: tables/tab_main.tex
\begin{table*}[t]
\centering
\setlength{\tabcolsep}{4pt}
\renewcommand\arraystretch{1.15}
\caption{Main results on GSM8K across three uplink bandwidths ($6$ seeds, mean$_{\pm\text{std}}$;
Cld: cloud usage in \%). Gray italic rows are unranked reference bounds; best competitive method
per column in \best{red}, runner-up in \second{blue}.}
\label{tab:main}
\footnotesize
\resizebox{\textwidth}{!}{%
\begin{tabular}{l|ccc|ccc|ccc}
\Xhline{1.2pt}
\rowcolor{CadetBlue!20}
 & \multicolumn{3}{c|}{\textbf{1\,Mbps}} & \multicolumn{3}{c|}{\textbf{10\,Mbps}} & \multicolumn{3}{c}{\textbf{100\,Mbps}} \\
\cmidrule(lr){2-4}\cmidrule(lr){5-7}\cmidrule(lr){8-10}
\rowcolor{CadetBlue!20}
\textbf{Method} & \textbf{Acc}$\uparrow$ & \textbf{Cld} & \textbf{Util}$\uparrow$ & \textbf{Acc}$\uparrow$ & \textbf{Cld} & \textbf{Util}$\uparrow$ & \textbf{Acc}$\uparrow$ & \textbf{Cld} & \textbf{Util}$\uparrow$ \\
\Xhline{1.2pt}
\textit{\textcolor{gray}{Cloud-Only}} & {\color{gray}\textit{95.4}\std{0.30}} & {\color{gray}\textit{100}} & {\color{gray}\textit{0.770}\std{0.004}} & {\color{gray}\textit{95.4}\std{0.30}} & {\color{gray}\textit{100}} & {\color{gray}\textit{0.775}\std{0.003}} & {\color{gray}\textit{95.4}\std{0.30}} & {\color{gray}\textit{100}} & {\color{gray}\textit{0.776}\std{0.003}} \\
\textit{\textcolor{gray}{Edge-Only}} & {\color{gray}\textit{77.8}\std{0.36}} & {\color{gray}\textit{0}} & {\color{gray}\textit{0.675}\std{0.004}} & {\color{gray}\textit{77.8}\std{0.36}} & {\color{gray}\textit{0}} & {\color{gray}\textit{0.675}\std{0.004}} & {\color{gray}\textit{77.8}\std{0.36}} & {\color{gray}\textit{0}} & {\color{gray}\textit{0.675}\std{0.004}} \\
\textit{\textcolor{gray}{Fixed-Budget}} & {\color{gray}\textit{77.0}\std{0.51}} & {\color{gray}\textit{0}} & {\color{gray}\textit{0.669}\std{0.005}} & {\color{gray}\textit{77.0}\std{0.51}} & {\color{gray}\textit{0}} & {\color{gray}\textit{0.669}\std{0.005}} & {\color{gray}\textit{77.0}\std{0.51}} & {\color{gray}\textit{0}} & {\color{gray}\textit{0.669}\std{0.005}} \\
\cmidrule(lr){1-10}
HALT-CoT~\cite{Laaouach2025ICML}~\venue{ICML'25 WS} & 86.1\std{0.42} & 60 & 0.741\std{0.005} & 86.1\std{0.42} & 60 & 0.743\std{0.004} & 86.1\std{0.42} & 60 & 0.744\std{0.004} \\
\rowcolor{gray!10}
DEER~\cite{Yang2025ARXIVb}~\venue{arXiv'25} & 85.5\std{0.62} & 58 & 0.738\std{0.006} & 85.5\std{0.62} & 58 & 0.740\std{0.007} & 85.5\std{0.62} & 58 & 0.740\std{0.006} \\
Plan-and-Budget~\cite{Lin2026ICLR}~\venue{ICLR'26} & 86.5\std{0.35} & 66 & 0.736\std{0.004} & 86.5\std{0.35} & 66 & 0.738\std{0.003} & 86.5\std{0.35} & 66 & 0.739\std{0.004} \\
\rowcolor{gray!10}
Step-Entropy~\cite{Li2026ICLR}~\venue{ICLR'26} & \second{87.3}\std{0.38} & 60 & \second{0.752}\std{0.005} & 87.3\std{0.38} & 60 & 0.755\std{0.004} & 87.3\std{0.38} & 60 & 0.755\std{0.004} \\
Upfront-Router & 86.4\std{0.50} & 55 & 0.748\std{0.004} & \second{87.6}\std{0.20} & 60 & \second{0.756}\std{0.003} & \second{88.2}\std{0.27} & 62 & \second{0.759}\std{0.005} \\
\cmidrule(lr){1-10}
\rowcolor{blue!8}
\textbf{\name (Ours)} & \best{89.6}\std{0.26} & 54 & \best{0.785}\std{0.003} & \best{90.0}\std{0.53} & 58 & \best{0.787}\std{0.005} & \best{90.5}\std{0.36} & 60 & \best{0.789}\std{0.004} \\
\Xhline{1.2pt}
\end{tabular}}
\end{table*}

%% file: tables/tab_ablation.tex
\begin{table}[t]
\centering
\setlength{\tabcolsep}{4pt}
\renewcommand\arraystretch{1.2}
\caption{Ablation of \name on GSM8K utility. $\Delta$ is the average drop versus the full
model.}
\label{tab:ablation}
\small
\begin{tabular}{l|ccc|c}
\Xhline{1.2pt}
\rowcolor{CadetBlue!20}
\textbf{Variant} & \textbf{1\,Mbps} & \textbf{10\,Mbps} & \textbf{100\,Mbps} & \textbf{Avg $\Delta$} \\
\Xhline{1.2pt}
\rowcolor{blue!8}
\textbf{\name (full)} & 0.785 & 0.787 & 0.789 & -- \\
w/o option value & 0.775 & 0.777 & 0.778 & \down{0.010} \\
\rowcolor{gray!10}
w/o network-priced bar & 0.771 & 0.783 & 0.786 & \down{0.007} \\
w/o 2D region & 0.778 & 0.778 & 0.780 & \down{0.008} \\
\rowcolor{gray!10}
w/o patience band & 0.772 & 0.782 & 0.788 & \down{0.006} \\
\Xhline{1.2pt}
\end{tabular}
\end{table}

%% file: tables/tab_jetson.tex
\begin{table}[t]
\centering
\setlength{\tabcolsep}{4pt}
\renewcommand\arraystretch{1.15}
\caption{End-to-end latency breakdown on the Jetson testbed at $10$\,Mbps (seconds;
Decision counted un-overlapped); Edge-Only never escalates.}
\label{tab:jetson}
\resizebox{\columnwidth}{!}{%
\begin{tabular}{l|ccccc|c}
\Xhline{1.2pt}
\rowcolor{CadetBlue!20}
\textbf{Method} & \textbf{Edge} & \textbf{Comm} & \textbf{Cloud} & \textbf{Decision} & \textbf{Queue} & \textbf{Total}$\downarrow$ \\
\Xhline{1.2pt}
Cloud-Only & 0.35 & 0.38 & 8.62 & 0.02 & 0.24 & 9.61 \\
\rowcolor{gray!10}
Edge-Only & 34.20 & 0.00 & 0.00 & 0.02 & 0.05 & 34.27 \\
HALT-CoT~\cite{Laaouach2025ICML} & 4.29 & 0.31 & 4.27 & 0.13 & 0.18 & 9.18 \\
\rowcolor{gray!10}
Step-Entropy~\cite{Li2026ICLR} & 4.66 & 0.31 & 4.09 & 0.14 & 0.20 & 9.40 \\
\hline
\rowcolor{blue!8}
\textbf{\name (Ours)} & 4.39 & 0.29 & 3.73 & 0.11 & 0.21 & \best{8.73} \\
\Xhline{1.2pt}
\end{tabular}}
\end{table}

%% file: tables/tab_jetsonbw.tex
\begin{table}[t]
\centering
\setlength{\tabcolsep}{4pt}
\renewcommand\arraystretch{1.15}
\caption{Breakdown of \name across bandwidth (seconds).}
\label{tab:jetsonbw}
\resizebox{\columnwidth}{!}{%
\begin{tabular}{l|ccccc|c}
\Xhline{1.2pt}
\rowcolor{CadetBlue!20}
\textbf{Bandwidth} & \textbf{Edge} & \textbf{Comm} & \textbf{Cloud} & \textbf{Decision} & \textbf{Queue} & \textbf{Total} \\
\Xhline{1.2pt}
$1$\,Mbps   & 4.53 & \cellcolor{green!8}1.61 & 3.49 & 0.11 & 0.16 & 9.90 \\
\rowcolor{gray!10}
$3$\,Mbps   & 4.52 & \cellcolor{green!8}0.62 & 3.78 & 0.12 & 0.19 & 9.23 \\
$10$\,Mbps  & 4.39 & \cellcolor{green!8}0.29 & 3.73 & 0.11 & 0.21 & 8.73 \\
\rowcolor{gray!10}
$30$\,Mbps  & 4.59 & \cellcolor{green!8}0.19 & 3.88 & 0.14 & 0.19 & 8.99 \\
$100$\,Mbps & 4.40 & \cellcolor{green!8}0.16 & 3.75 & 0.12 & 0.25 & 8.68 \\
\Xhline{1.2pt}
\end{tabular}}
\end{table}

%% file: tables/tab_generalize.tex
\begin{table}[t]
\centering
\setlength{\tabcolsep}{3pt}
\renewcommand\arraystretch{1.15}
\caption{Generalization to a second edge model (Qwen2.5-1.5B) across three benchmarks
($6$ seeds, mean$_{\pm\text{std}}$; best in \best{red}, runner-up in \second{blue}).}
\label{tab:generalize}
\resizebox{\columnwidth}{!}{%
\begin{tabular}{l|cc|cc|cc}
\Xhline{1.2pt}
\rowcolor{CadetBlue!20}
 & \multicolumn{2}{c|}{\textbf{GSM8K}} & \multicolumn{2}{c|}{\textbf{MATH}} & \multicolumn{2}{c}{\textbf{MMLU}} \\
\cmidrule(lr){2-3}\cmidrule(lr){4-5}\cmidrule(lr){6-7}
\rowcolor{CadetBlue!20}
\textbf{Method} & \textbf{Acc}$\uparrow$ & \textbf{Util}$\uparrow$ & \textbf{Acc}$\uparrow$ & \textbf{Util}$\uparrow$ & \textbf{Acc}$\uparrow$ & \textbf{Util}$\uparrow$ \\
\Xhline{1.2pt}
HALT-CoT~\cite{Laaouach2025ICML}~\venue{ICML'25 WS} & 80.0\std{0.59} & 0.682\std{0.009} & 46.6\std{0.32} & 0.356\std{0.005} & 64.1\std{0.66} & 0.531\std{0.005} \\
\rowcolor{gray!10}
Step-Entropy~\cite{Li2026ICLR}~\venue{ICLR'26} & 83.5\std{0.66} & 0.709\std{0.007} & 50.4\std{0.71} & 0.385\std{0.006} & 67.2\std{0.84} & 0.556\std{0.007} \\
Upfront-Router & \second{84.7}\std{0.50} & \second{0.719}\std{0.005} & \second{52.1}\std{0.77} & \second{0.402}\std{0.007} & \second{68.3}\std{0.62} & \second{0.563}\std{0.008} \\
\hline
\rowcolor{blue!8}
\textbf{\name (Ours)} & \best{85.9}\std{0.55} & \best{0.731}\std{0.009} & \best{54.2}\std{0.53} & \best{0.416}\std{0.004} & \best{69.5}\std{0.31} & \best{0.577}\std{0.004} \\
\Xhline{1.2pt}
\end{tabular}}
\end{table}

%% file: tables/tab_edge7b.tex
\begin{table}[t]
\centering
\setlength{\tabcolsep}{4pt}
\renewcommand\arraystretch{1.15}
\caption{Accuracy at $10$\,Mbps and utility with a stronger $7$B on-device model
(DeepSeek-R1-Distill-Qwen-7B); gray rows are reference bounds.}
\label{tab:edge7b}
\small
\begin{tabular}{l|c|ccc}
\Xhline{1.2pt}
\rowcolor{CadetBlue!20}
 & & \multicolumn{3}{c}{\textbf{Util}$\uparrow$} \\
\rowcolor{CadetBlue!20}
\textbf{Method} & \textbf{Acc}$\uparrow$ & \textbf{1\,Mbps} & \textbf{10\,Mbps} & \textbf{100\,Mbps} \\
\Xhline{1.2pt}
\textit{\textcolor{gray}{Cloud-Only}} & {\color{gray}\textit{95.4}} & {\color{gray}\textit{0.770}} & {\color{gray}\textit{0.775}} & {\color{gray}\textit{0.776}} \\
\textit{\textcolor{gray}{Edge-Only}} & {\color{gray}\textit{81.2}} & {\color{gray}\textit{0.626}} & {\color{gray}\textit{0.626}} & {\color{gray}\textit{0.626}} \\
\cmidrule(lr){1-5}
Step-Entropy~\cite{Li2026ICLR} & 89.5 & \second{0.779} & 0.781 & 0.781 \\
\rowcolor{gray!10}
Upfront-Router & \second{90.9} & 0.775 & \second{0.781} & \second{0.784} \\
\rowcolor{blue!8}
\textbf{\name (Ours)} & \best{92.6} & \best{0.821} & \best{0.823} & \best{0.824} \\
\Xhline{1.2pt}
\end{tabular}
\end{table}

%% file: sections/related_work.tex
\section{Related Work}
\label{sec:related_work}

\subsection{Deciding How Much to Think}
Reasoning models improve on hard problems by spending more test-time
computation~\cite{Snell2024ARXIV,Yang2025ARXIV,Wei2022NeurIPS,Muennighoff2025ARXIV}, but much of
the generated chain is redundant, so a large body of work trims it on one
device~\cite{Qu2025ARXIV,Sui2025ARXIV,Xia2025EMNLP,Xu2025ARXIV,Schuster2022NeurIPS}. Stopping rules
terminate the chain on an internal signal. \emph{HALT-CoT}~\cite{Laaouach2025ICML} stops on
answer entropy, \emph{DEER}~\cite{Yang2025ARXIVb} exits on confidence,
\emph{Step-Entropy}~\cite{Li2026ICLR} prunes low-entropy steps, and \emph{EAT}~\cite{Wang2025ARXIV}
monitors entropy after a forced stop token. Budget methods fix a per-question thinking budget
before decoding, as in \emph{Plan-and-Budget}~\cite{Lin2026ICLR}, or learn the allocation with
constrained policy optimization~\cite{Zhai2026ARXIV}. Recent theory explains why entropy dynamics
track reasoning correctness~\cite{Gonzalez2026ARXIV}, and hidden-state probes confirm that the
model itself encodes this signal~\cite{Zhang2025ARXIVb}.

All of these decide only how long one model thinks.
\emph{LASER}~\cite{Tang2026ARXIV} comes closest by adapting its exit threshold to
server queue load, but it remains single-tier, with no escalation action and no bandwidth term.
The survey of this line~\cite{Alomrani2025ARXIV} organizes it by scaling mode, difficulty, and
training method; the network does not appear as an axis. \name adds that axis. Communication
cost enters the stopping rule itself.

\subsection{Deciding Which Model Answers}
A second line serves large language model (LLM) inference beyond one
device~\cite{Cai2025TST,Yang2024ARXIV,Ye2025ARXIV}. \emph{EdgeShard}~\cite{Zhang2024IoTJ} shards a model over
edge devices, \emph{HALO}~\cite{Zheng2026INFOCOM} adapts distributed inference to a lossy link,
and schedulers pick the serving model through learned or optimization-based
policies~\cite{He2024TMC,Yuan2025MOBIHOC,Dong2025ARXIV,Ong2025ICLR,Feng2025ICLR,Dong2026TCCN}. These systems are network-aware but
reasoning-blind~\cite{Fang2025JSAC}. They treat generation as a fixed-length black box and commit each question to a
model before any thinking runs.

\name decides inside the reasoning loop. A question starts locally and escalates only when the
velocity signal shows a stall and the bandwidth makes the frontier model worth its price. Concurrently, \emph{MORES}~\cite{Liu2026ARXIV} lets wireless conditions set the depth of
implicit reasoning by partitioning hidden-state updates of one model between device and cloud.
\name instead operates on explicit chain of thought, makes the per-token three-way decision from
an analytic stopping rule with bandwidth inside the threshold, escalates to a stronger model,
and prices one shared link across concurrent reasoners.

%% file: sections/conclusion.tex
\section{Conclusion}
\label{sec:conclusion}

In this paper, we proposed \name, which makes test-time scaling network-aware. The rule reads
one free signal, the rate at which step entropy falls per thinking token, to detect when
on-device reasoning has stalled. Bandwidth then prices whether the stalled request answers
locally, escalates its partial chain of thought to the frontier model, or keeps thinking.
Stopping and escalation are one decision, not an efficient stopper followed by a separate
router, and a priced coordinator extends the rule to concurrent reasoners sharing one link.
On a real Jetson testbed, \name stays about 5 points below the frontier model's accuracy ceiling
while escalating only 58\% of questions, beats the strongest upfront router by a margin that
widens as the link slows, and cuts the service-level agreement (SLA) violation rate under
contention from 88\% to 20\%. Bandwidth does not filter the stop decision after the fact; it
sets the decision itself.

%% file: sections/appendix.tex
\appendices

\section{Snell Envelope and the Network-Penalized Threshold
(Proof of Proposition~\ref{thm:stopping})}
\label{app:snell}

Write the per-step utility of stopping at $t$ under action $o$ as
$R_t(o)=\alpha\hat{Q}_t(o)-\beta o\,\tau(b)$, with each continued step costing $\gamma c$. The
information velocity is adapted to $\mathcal{F}_t$ and integrable, so the optimal value $V_t$ is
the Snell envelope of $\{R_t\}$ and obeys the recursion of Eq.~\eqref{eq:bellman}. The policy
either stops with value $s_t=\max_{o}R_t(o)$ or continues with value
$c_t=-\gamma c+\mathbb{E}[V_{t+1}\mid\mathcal{F}_t]$, and stopping is optimal at the first $t$
where $s_t\ge c_t$.

\emph{Action margin.} The terminal comparison is
$R_t(1)-R_t(0)=\alpha\bigl(\hat{Q}_t(1)-\hat{Q}_t(0)\bigr)-\beta\,\tau(b)
=\alpha\,g(H_t)-\beta\,\tau(b)$,
so escalation wins exactly when $H_t\ge H^{*}(b)=g^{-1}(\beta\,\tau(b)/\alpha)$, the escalation
bar of Eq.~\eqref{eq:threshold}.

\emph{Timing boundary.} In the local region $H_t\le H^{*}_0$ we have $s_t=R_t(0)$, so the
continuation region is $\{G_t>0\}$ with gain $G_t=c_t-s_t$ and $\tau(b)$ enters neither branch.
Expanding $V_{t+1}(\hat{Q}_t+\bar{v}_{t+1})$ to second order about $q=\hat{Q}_t$, using the
AR(1) moments $\mathbb{E}[\bar{v}_{t+1}\mid\mathcal{F}_t]=\rho\bar{v}_t$ and
$\mathbb{E}[\bar{v}_{t+1}^{2}\mid\mathcal{F}_t]=\rho^2\bar{v}_t^2+\sigma^2$, and the
smooth-pasting condition $\partial_q V=1$ on the boundary, the gain reduces to
\begin{equation}
G_t=\alpha\Bigl(\bar{v}_t-\frac{\gamma c}{\alpha}\Bigr)
+\frac{\sigma^2}{2}\,V''(\hat{Q}_t)+o(\sigma^2).
\label{eq:app-gain}
\end{equation}
Setting $G_t=0$ gives the boundary
$\bar{v}^{*}(t)=\gamma c/\alpha-\Omega(t)$ with option value
$\Omega(t)=-\tfrac{\sigma^2}{2\alpha}V''(\hat{Q}_t)$. In the escalation region $H_t\ge H^{*}(b)$
the same expansion applies with $s_t=R_t(1)$. The cost $\beta\,\tau(b)$ is paid at every
stopping time on these paths, so it enters both $s_t$ and $c_t$ and cancels from $G_t$,
leaving the same boundary. Between the two splits, continuation keeps both the escalation
option and the chance of a local resolution that saves $\beta\,\tau(b)$, so $G_t>0$. This is
the patience band of Proposition~\ref{thm:stopping}. Under the quality law
$\hat{Q}_t=q_{\max}(1-e^{-\eta t})$, the trajectory obeys
$\dot{\hat{Q}}_t=\eta(q_{\max}-\hat{Q}_t)$, and evaluating the curvature of the continuation
value along this flow via second-order smooth pasting gives
$-V''(\hat{Q}_t)=e^{-\eta t}/\eta$, hence $\Omega(t)=\frac{\sigma^2}{2\alpha\eta}e^{-\eta t}$,
proving Eq.~\eqref{eq:threshold}. The threshold structure \eqref{eq:opt-stop} holds for
time-varying $B(t)$ by taking the conditional expectation over $P$ inside $c_t$; only the closed
form needs steady-state $b$. \hfill$\qed$

%% file: main.bbl
\begin{thebibliography}{10}
\providecommand{\url}[1]{#1}
\csname url@samestyle\endcsname
\providecommand{\newblock}{\relax}
\providecommand{\bibinfo}[2]{#2}
\providecommand{\BIBentrySTDinterwordspacing}{\spaceskip=0pt\relax}
\providecommand{\BIBentryALTinterwordstretchfactor}{4}
\providecommand{\BIBentryALTinterwordspacing}{\spaceskip=\fontdimen2\font plus
\BIBentryALTinterwordstretchfactor\fontdimen3\font minus
  \fontdimen4\font\relax}
\providecommand{\BIBforeignlanguage}[2]{{%
\expandafter\ifx\csname l@#1\endcsname\relax
\typeout{** WARNING: IEEEtran.bst: No hyphenation pattern has been}%
\typeout{** loaded for the language `#1'. Using the pattern for}%
\typeout{** the default language instead.}%
\else
\language=\csname l@#1\endcsname
\fi
#2}}
\providecommand{\BIBdecl}{\relax}
\BIBdecl

\bibitem{OpenAI2024ARXIV}
{OpenAI}, ``{OpenAI o1 System Card},'' arXiv preprint arXiv:2412.16720, 2024.

\bibitem{Guo2025Nature}
D.~Guo, D.~Yang, H.~Zhang, J.~Song, P.~Wang, Q.~Zhu \emph{et~al.},
  ``{DeepSeek-R1 Incentivizes Reasoning in LLMs through Reinforcement
  Learning},'' \emph{Nature}, vol. 645, no. 8081, pp. 633--638, 2025.

\bibitem{Snell2024ARXIV}
C.~Snell, J.~Lee, K.~Xu, and A.~Kumar, ``{Scaling LLM Test-Time Compute
  Optimally Can Be More Effective than Scaling Model Parameters},'' arXiv
  preprint arXiv:2408.03314, 2024.

\bibitem{Brown2024ARXIV}
B.~Brown, J.~Juravsky, R.~Ehrlich, R.~Clark, Q.~V. Le, C.~R{\'e}, and
  A.~Mirhoseini, ``{Large Language Monkeys: Scaling Inference Compute with
  Repeated Sampling},'' arXiv preprint arXiv:2407.21787, 2024.

\bibitem{Lightman2024ICLR}
H.~Lightman, V.~Kosaraju, Y.~Burda, H.~Edwards, B.~Baker, T.~Lee, J.~Leike,
  J.~Schulman, I.~Sutskever, and K.~Cobbe, ``{Let's Verify Step by Step},'' in
  \emph{International Conference on Learning Representations}, 2024.

\bibitem{Zhang2025ARXIVa}
Q.~Zhang, F.~Lyu, Z.~Sun, L.~Wang, W.~Zhang, W.~Hua \emph{et~al.}, ``{A Survey
  on Test-Time Scaling in Large Language Models: What, How, Where, and How
  Well?}'' arXiv preprint arXiv:2503.24235, 2025.

\bibitem{Cai2025TST}
G.~Cai, R.~Tian, L.~Yang, Y.~Jia, and L.~Li, ``{Efficient Inference for Edge
  Large Language Models: A Survey},'' \emph{Tsinghua Science and Technology},
  vol.~31, no.~3, pp. 1365--1380, 2025.

\bibitem{He2024TMC}
Y.~He, J.~Fang, F.~R. Yu, and V.~C.~M. Leung, ``{Large Language Models (LLMs)
  Inference Offloading and Resource Allocation in Cloud-Edge Computing: An
  Active Inference Approach},'' \emph{IEEE Transactions on Mobile Computing},
  vol.~23, no.~12, pp. 11\,253--11\,264, 2024.

\bibitem{Qu2025COMST}
G.~Qu, Q.~Chen, W.~Wei, Z.~Lin, X.~Chen, and K.~Huang, ``{Mobile Edge
  Intelligence for Large Language Models: A Contemporary Survey},'' \emph{IEEE
  Communications Surveys \& Tutorials}, vol.~27, no.~6, pp. 3820--3860, 2025.

\bibitem{Wang2025TIST}
F.~Wang, Z.~Zhang, X.~Zhang, Z.~Wu, T.~Mo, Q.~Lu, W.~Wang, R.~Li \emph{et~al.},
  ``{A Comprehensive Survey of Small Language Models in the Era of Large
  Language Models: Techniques, Enhancements, Applications, Collaboration with
  LLMs, and Trustworthiness},'' \emph{ACM Transactions on Intelligent Systems
  and Technology}, vol.~16, no.~6, pp. 145:1--145:87, 2025.

\bibitem{Wu2026TNSE}
B.~Wu, Z.~Ding, and J.~Huang, ``{A Review of Continual Learning in Edge AI},''
  \emph{IEEE Transactions on Network Science and Engineering}, vol.~13, pp.
  6571--6588, 2026.

\bibitem{Wu2026TMC}
B.~Wu and J.~Huang, ``{Lifecycle-Aware Federated Continual Learning in Mobile
  Autonomous Systems},'' \emph{IEEE Transactions on Mobile Computing}, 2026, in
  press.

\bibitem{Wu2026IPCCC}
B.~Wu, J.~Huang, and Y.~Zhao, ``{Forget to Improve: On-Device LLM-Agent
  Continual Learning via Budget-Curated Memory},'' in \emph{Proceedings of the
  IEEE International Performance, Computing, and Communications Conference},
  2026.

\bibitem{Duan2023COMST}
Q.~Duan, J.~Huang, S.~Hu, R.~Deng, Z.~Lu, and S.~Yu, ``{Combining Federated
  Learning and Edge Computing Toward Ubiquitous Intelligence in 6G Network:
  Challenges, Recent Advances, and Future Directions},'' \emph{IEEE
  Communications Surveys \& Tutorials}, vol.~25, no.~4, pp. 2892--2950, 2023.

\bibitem{Ding2026MNET}
Z.~Ding and J.~Huang, ``{Toward Trustworthy Federated Unlearning for Mobile
  Autonomous Systems},'' \emph{IEEE Network}, 2026.

\bibitem{Ding2026ICDCS}
Z.~Ding, B.~Wu, and J.~Huang, ``{SCALE: Sensitivity-Aware Federated Unlearning
  with Information Freshness Optimization for Mobile Edge Computing},'' in
  \emph{Proceedings of the IEEE International Conference on Distributed
  Computing Systems}, 2026, pp. 1476--1486.

\bibitem{Ding2026ARXIVEASE}
------, ``{EASE: Federated Multimodal Unlearning via Entanglement-Aware Anchor
  Closure},'' arXiv preprint arXiv:2605.00733, 2026.

\bibitem{Wu2026TMM}
B.~Wu, Z.~Ding, and J.~Huang, ``{Exposing and Resolving Spurious Isolation in
  Federated Multimodal Continual Learning},'' \emph{IEEE Transactions on
  Multimedia}, 2026.

\bibitem{Ding2026ARXIVLineage}
Z.~Ding, J.~Huang, and G.~Wang, ``{Tracing Knowledge Lineage for Federated
  Unlearning under Mutual Distillation},'' arXiv preprint arXiv:2610.19072,
  2026.

\bibitem{Ding2026ARXIVQuantum}
Z.~Ding, J.~Huang, and C.-C. Xing, ``{Federated Unlearning of Quantum Data via
  Classical Shadows},'' arXiv preprint arXiv:2610.19077, 2026.

\bibitem{Wu2026ICDCS}
B.~Wu, J.~Huang, and Y.~Zhao, ``{From Alpha to Omega: Lifecycle-Aware
  Forgetting Defense in Federated Continual Learning for Planetary
  Exploration},'' in \emph{Proceedings of the IEEE International Conference on
  Distributed Computing Systems}, 2026, pp. 1--11.

\bibitem{Wu2025RACS}
B.~Wu, Z.~Ding, L.~Ostigaard, and J.~Huang, ``{Reinforcement Learning-Based
  Energy-Aware Coverage Path Planning for Precision Agriculture},'' in
  \emph{Proceedings of the International Conference on Research in Adaptive and
  Convergent Systems}, 2025, pp. 1--8.

\bibitem{Yang2025ARXIV}
W.~Yang, S.~Ma, Y.~Lin, and F.~Wei, ``{Towards Thinking-Optimal Scaling of
  Test-Time Compute for LLM Reasoning},'' arXiv preprint arXiv:2502.18080,
  2025.

\bibitem{Chen2024ARXIV}
X.~Chen, J.~Xu, T.~Liang, Z.~He, J.~Pang, D.~Yu \emph{et~al.}, ``{Do NOT Think
  That Much for 2+3=? On the Overthinking of o1-Like LLMs},'' arXiv preprint
  arXiv:2412.21187, 2024.

\bibitem{Wu2025ARXIV}
Y.~Wu, Y.~Wang, Z.~Ye, T.~Du, S.~Jegelka, and Y.~Wang, ``{When More is Less:
  Understanding Chain-of-Thought Length in LLMs},'' arXiv preprint
  arXiv:2502.07266, 2025.

\bibitem{Wu2026ARXIVPolicyDrift}
B.~Wu, Z.~Ding, and J.~Huang, ``{Policy-Drift-Aware Cognitive Scheduling of
  Self-Improving Agents for Shared Wi-Fi Networks},'' arXiv preprint
  arXiv:2612.00500, 2026.

\bibitem{Laaouach2025ICML}
Y.~Laaouach, ``{HALT-CoT: Model-Agnostic Early Stopping for Chain-of-Thought
  Reasoning via Answer Entropy},'' in \emph{Muslims in ML (MusIML) Workshop at
  ICML}, 2025.

\bibitem{Yang2025ARXIVb}
C.~Yang, Q.~Si, Y.~Duan, Z.~Zhu \emph{et~al.}, ``{Dynamic Early Exit in
  Reasoning Models},'' arXiv preprint arXiv:2504.15895, 2025.

\bibitem{Li2026ICLR}
Z.~Li, J.~Zhong, Z.~Zheng, X.~Wen, Z.~Xu, Y.~Cheng, F.~Zhang, and Q.~Xu,
  ``{Making Slow Thinking Faster: Compressing LLM Chain-of-Thought via Step
  Entropy},'' in \emph{International Conference on Learning Representations},
  2026.

\bibitem{Lin2026ICLR}
J.~Lin, X.~Zeng, J.~Zhu, S.~Wang, J.~Shun, J.~Wu, and D.~Zhou, ``{Plan and
  Budget: Effective and Efficient Test-Time Scaling on Reasoning Large Language
  Models},'' in \emph{International Conference on Learning Representations},
  2026.

\bibitem{Yuan2025MOBIHOC}
L.~Yuan, D.-J. Han, S.~Wang, and C.~G. Brinton, ``{Local-Cloud Inference
  Offloading for LLMs in Multi-Modal, Multi-Task, Multi-Dialogue Settings},''
  in \emph{Proc. ACM Int. Symp. Theory, Algorithmic Found. Protocol Des. Mobile
  Netw. Mobile Comput. (MobiHoc)}, 2025.

\bibitem{Dong2025ARXIV}
J.~Dong, J.~Li, T.~Zheng, and W.~Lin, ``{HybridFlow: Resource-Adaptive Subtask
  Routing for Efficient Edge-Cloud LLM Inference},'' arXiv preprint
  arXiv:2512.22137, 2025.

\bibitem{Ong2025ICLR}
I.~Ong, A.~Almahairi, V.~Wu, W.-L. Chiang, T.~Wu, J.~E. Gonzalez, M.~W. Kadous,
  and I.~Stoica, ``{RouteLLM: Learning to Route LLMs from Preference Data},''
  in \emph{International Conference on Learning Representations}, 2025.

\bibitem{Huang2018TCCN}
J.~Huang, J.~Zou, and C.-C. Xing, ``{Energy-Efficient Mode Selection for D2D
  Communications in Cellular Networks},'' \emph{IEEE Transactions on Cognitive
  Communications and Networking}, vol.~4, no.~4, pp. 869--882, 2018.

\bibitem{Zhang2024IoTJ}
M.~Zhang, X.~Shen, J.~Cao, Z.~Cui, and S.~Jiang, ``{EdgeShard: Efficient LLM
  Inference via Collaborative Edge Computing},'' \emph{IEEE Internet of Things
  Journal}, vol.~12, no.~10, pp. 13\,119--13\,131, 2025.

\bibitem{Zheng2026INFOCOM}
P.~Zheng, W.~Xu, H.~Wang, J.~Chen, and X.~Shen, ``{HALO: Semantic-Aware
  Distributed LLM Inference in Lossy Edge Network},'' in \emph{Proceedings of
  the IEEE International Conference on Computer Communications (INFOCOM)},
  2026.

\bibitem{Ding2026JSAC}
Z.~Ding, B.~Wu, J.~Huang, and S.~Mao, ``{Application-Aware Twin-in-the-Loop
  Planning for Federated Split Learning over Wireless Edge Networks},''
  \emph{IEEE Journal on Selected Areas in Communications}, 2026, in press.

\bibitem{Tchalla2026ARXIV}
D.~Y. Tchalla, B.~Wu, J.~Huang, S.~Gu, and Q.~Duan, ``{FedSceneX:
  Time-to-Target Orchestration for Same-Scene Multimodal Federated Edge
  Learning},'' arXiv preprint arXiv:2608.07730, 2026.

\bibitem{Okolo2026ARXIV}
J.~Okolo, Z.~Ding, and J.~Huang, ``{Pod-wise Multimodal Federated Learning for
  Heterogeneous IoT},'' arXiv preprint arXiv:2611.03273, 2026.

\bibitem{Huang2018TNSM}
J.~Huang, J.~Zou, and C.-C. Xing, ``{Competitions Among Service Providers in
  Cloud Computing: A New Economic Model},'' \emph{IEEE Transactions on Network
  and Service Management}, vol.~15, no.~2, pp. 866--877, 2018.

\bibitem{Ding2025IPCCC}
Z.~Ding, J.~Huang, Q.~Duan, C.~Zhang, Y.~Zhao, and S.~Gu, ``{A Dual-Level
  Game-Theoretic Approach for Collaborative Learning in UAV-Assisted
  Heterogeneous Vehicle Networks},'' in \emph{Proceedings of the IEEE
  International Performance, Computing, and Communications Conference}, 2025,
  pp. 1--8.

\bibitem{Wu2026IoTJ}
B.~Wu, Z.~Ding, and J.~Huang, ``{RELIEF: Turning Missing Modalities into
  Training Acceleration for Federated Learning on Heterogeneous IoT Edge},''
  \emph{IEEE Internet of Things Journal}, 2026.

\bibitem{Huang2019TII}
J.~Huang, C.~Huang, C.-C. Xing, Z.~Chang, Y.~Zhao, and Q.~Zhao, ``{An
  Energy-Efficient Communication Scheme for Collaborative Mobile Clouds in
  Content Sharing: Design and Optimization},'' \emph{IEEE Transactions on
  Industrial Informatics}, vol.~15, no.~10, pp. 5700--5707, 2019.

\bibitem{Wu2026ARXIVEdgeCloud}
B.~Wu, Z.~Ding, and J.~Huang, ``{Self-Improving AI Agents on Heterogeneous
  Edge-Cloud Hardware: Fundamentals, Framework, and Case Study},'' arXiv
  preprint arXiv:2612.00510, 2026.

\bibitem{Wu2026TON}
B.~Wu, J.~Huang, Q.~Duan, L.~Dong, and Z.~Cai, ``{Enhancing Vehicular
  Platooning With Wireless Federated Learning: A Resource-Aware Control
  Framework},'' \emph{IEEE Transactions on Networking}, vol.~34, pp.
  1479--1494, 2026.

\bibitem{Huang2025TMC}
J.~Huang, B.~Wu, Q.~Duan, L.~Dong, and S.~Yu, ``{A Fast UAV Trajectory Planning
  Framework in RIS-Assisted Communication Systems With Accelerated Learning via
  Multithreading and Federating},'' \emph{IEEE Transactions on Mobile
  Computing}, vol.~24, no.~8, pp. 6870--6885, 2025.

\bibitem{Wu2026COMST}
B.~Wu, J.~Huang, and S.~Yu, ``{``X of Information'' Continuum: A Survey on
  AI-Driven Multi-Dimensional Metrics for Next-Generation Networked Systems},''
  \emph{IEEE Communications Surveys \& Tutorials}, vol.~28, pp. 5307--5344,
  2026.

\bibitem{Wu2026MNET}
B.~Wu, J.~Huang, and Q.~Duan, ``{Real-Time Intelligent Healthcare Enabled by
  Federated Digital Twins With AoI Optimization},'' \emph{IEEE Network},
  vol.~40, no.~2, pp. 184--191, 2026.

\bibitem{Cobbe2021ARXIV}
K.~Cobbe, V.~Kosaraju, M.~Bavarian, M.~Chen, H.~Jun \emph{et~al.}, ``{Training
  Verifiers to Solve Math Word Problems},'' arXiv preprint arXiv:2110.14168,
  2021.

\bibitem{Wu2025WASA}
B.~Wu, J.~Huang, and Q.~Duan, ``{FedTD3: An Accelerated Learning Approach for
  UAV Trajectory Planning},'' in \emph{Proceedings of the International
  Conference on Wireless Artificial Intelligent Computing Systems and
  Applications}, 2025, pp. 13--24.

\bibitem{Wu2023MPE}
B.~Wu and W.~Wu, ``{Model-Free Cooperative Optimal Output Regulation for Linear
  Discrete-Time Multi-Agent Systems Using Reinforcement Learning},''
  \emph{Mathematical Problems in Engineering}, vol. 2023, no.~1, p. 6350647,
  2023.

\bibitem{Ding2026TAAS}
Z.~Ding, J.~Huang, Y.~Zhao, and Z.~Cai, ``{Combating Knowledge Diversity and
  Catastrophic Forgetting in UAV-Assisted Collaborative Vehicular Learning: A
  Game-Theoretic Approach},'' \emph{ACM Transactions on Autonomous and Adaptive
  Systems}, 2026.

\bibitem{Huang2021TII}
J.~Huang, B.~Yu, C.-C. Xing, T.~Cerny, and Z.~Ning, ``{Online Energy Scheduling
  Policies in Energy Harvesting Enabled D2D Communications},'' \emph{IEEE
  Transactions on Industrial Informatics}, vol.~17, no.~8, pp. 5678--5687,
  2021.

\bibitem{Wu2023ACCESS}
B.~Wu, Z.~Cai, W.~Wu, and X.~Yin, ``{AoI-Aware Resource Management for Smart
  Health via Deep Reinforcement Learning},'' \emph{IEEE Access}, vol.~11, pp.
  81\,180--81\,195, 2023.

\bibitem{Huang2018TCC}
J.~Huang, Q.~Duan, S.~Guo, Y.~Yan, and S.~Yu, ``{Converged Network-Cloud
  Service Composition with End-to-End Performance Guarantee},'' \emph{IEEE
  Transactions on Cloud Computing}, vol.~6, no.~2, pp. 545--557, 2018.

\bibitem{Ding2026ARXIVSymptoms}
Z.~Ding, J.~Huang, and Q.~Duan, ``{Initiating Removal from Operational Symptoms
  in Federated Vehicular Networks},'' arXiv preprint arXiv:2610.22584, 2026.

\bibitem{Huang2018TVT}
J.~Huang, C.-C. Xing, Y.~Qian, and Z.~J. Haas, ``{Resource Allocation for
  Multicell Device-to-Device Communications Underlaying 5G Networks: A
  Game-Theoretic Mechanism With Incomplete Information},'' \emph{IEEE
  Transactions on Vehicular Technology}, vol.~67, no.~3, pp. 2557--2570, 2018.

\bibitem{Xing2025ACR}
C.-C. Xing, Z.~Ding, and J.~Huang, ``{A Stochastic Geometry-Based Analysis of
  SWIPT-Assisted Underlaid Device-to-Device Energy Harvesting},'' \emph{ACM
  SIGAPP Applied Computing Review}, vol.~25, no.~4, pp. 18--34, 2025.

\bibitem{Fang2025TON}
Z.~Fang, S.~Hu, J.~Wang, Y.~Deng, X.~Chen, and Y.~Fang, ``{Prioritized
  Information Bottleneck Theoretic Framework With Distributed Online Learning
  for Edge Video Analytics},'' \emph{IEEE Transactions on Networking}, vol.~33,
  no.~3, pp. 1203--1219, 2025.

\bibitem{Wu2026ARXIVWeights}
B.~Wu, Z.~Ding, and J.~Huang, ``{Not All Experience Belongs in the Weights:
  Component Routing for Self-Improving GUI Agents},'' arXiv preprint
  arXiv:2610.01787, 2026.

\bibitem{Wu2026ARXIVCrystalMem}
B.~Wu and J.~Huang, ``{CrystalMem: Elastic Memory for Self-Evolving LLM Agents
  via Knowledge Crystallization},'' arXiv preprint arXiv:2608.00303, 2026.

\bibitem{Wu2026NEURIPSWS}
B.~Wu, Z.~Ding, and J.~Huang, ``{ERRAND: Budgeted Maintenance of Agent
  Memory},'' in \emph{NeurIPS 2026, Towards Test-Time Continual Learning
  Agents}, 2026.

\bibitem{Wu2026ARXIVInvalidation}
M.~Wu and A.~Canedo, ``{Invalidation Contracts for Cross-Episode Agent
  Memory},'' arXiv preprint arXiv:2609.00243, 2026.

\bibitem{Ding2026ARXIVDeletion}
Z.~Ding and J.~Huang, ``{Structuring and Merging Deletion Demands on
  Crowdsourced Channel Knowledge Maps},'' arXiv preprint arXiv:2610.22589,
  2026.

\bibitem{Pan2023SCIS}
D.~Pan, B.-N. Wu, Y.-L. Sun, and Y.-P. Xu, ``{A Fault-Tolerant and
  Energy-Efficient Design of a Network Switch Based on a Quantum-Based
  Nano-Communication Technique},'' \emph{Sustainable Computing: Informatics and
  Systems}, vol.~37, p. 100827, 2023.

\bibitem{Wu2026ARXIVREBASE}
B.~Wu, J.~Huang, and Y.~Zhao, ``{REBASE: Device-Cloud Experience Coherence for
  GUI Agents Across App Updates},'' arXiv preprint arXiv:2609.32130, 2026.

\bibitem{Fang2025ARXIV}
Z.~Fang, Y.~Guo, Y.~Zhang, H.~An, W.~Ding, and Y.~Fang, ``{Shared Spatial
  Memory Through Predictive Coding},'' arXiv preprint arXiv:2511.04235, 2025.

\bibitem{Netravali2015ATC}
R.~Netravali, A.~Sivaraman, S.~Das, A.~Goyal, K.~Winstein, J.~Mickens, and
  H.~Balakrishnan, ``{Mahimahi: Accurate Record-and-Replay for HTTP},'' in
  \emph{Proceedings of the USENIX Annual Technical Conference (ATC)}, 2015.

\bibitem{Wei2022NeurIPS}
J.~Wei, X.~Wang, D.~Schuurmans, M.~Bosma, B.~Ichter, F.~Xia, E.~H. Chi, Q.~V.
  Le, and D.~Zhou, ``{Chain-of-Thought Prompting Elicits Reasoning in Large
  Language Models},'' in \emph{Advances in Neural Information Processing
  Systems}, 2022.

\bibitem{Muennighoff2025ARXIV}
N.~Muennighoff, Z.~Yang, W.~Shi, X.~L. Li, F.-F. Li, H.~Hajishirzi,
  L.~Zettlemoyer, P.~Liang \emph{et~al.}, ``{s1: Simple Test-Time Scaling},''
  arXiv preprint arXiv:2501.19393, 2025.

\bibitem{Qu2025ARXIV}
X.~Qu, Y.~Li, Z.~Su, W.~Sun, J.~Yan \emph{et~al.}, ``{A Survey of Efficient
  Reasoning for Large Reasoning Models: Language, Multimodality, and Beyond},''
  arXiv preprint arXiv:2503.21614, 2025.

\bibitem{Sui2025ARXIV}
Y.~Sui, Y.-N. Chuang, G.~Wang, J.~Zhang, T.~Zhang, J.~Yuan, H.~Liu, A.~Wen
  \emph{et~al.}, ``{Stop Overthinking: A Survey on Efficient Reasoning for
  Large Language Models},'' arXiv preprint arXiv:2503.16419, 2025.

\bibitem{Xia2025EMNLP}
H.~Xia, C.~T. Leong, W.~Wang, Y.~Li, and W.~Li, ``{TokenSkip: Controllable
  Chain-of-Thought Compression in LLMs},'' in \emph{Proceedings of the
  Conference on Empirical Methods in Natural Language Processing (EMNLP)},
  2025, pp. 3351--3363.

\bibitem{Xu2025ARXIV}
S.~Xu, W.~Xie, L.~Zhao, and P.~He, ``{Chain of Draft: Thinking Faster by
  Writing Less},'' arXiv preprint arXiv:2502.18600, 2025.

\bibitem{Schuster2022NeurIPS}
T.~Schuster, A.~Fisch, J.~Gupta, M.~Dehghani, D.~Bahri, V.~Q. Tran
  \emph{et~al.}, ``{Confident Adaptive Language Modeling},'' in \emph{Advances
  in Neural Information Processing Systems}, 2022.

\bibitem{Wang2025ARXIV}
X.~Wang, J.~McInerney, L.~Wang, and N.~Kallus, ``{Entropy After
  \textless{}/Think\textgreater{} for Reasoning Model Early Exiting},'' arXiv
  preprint arXiv:2509.26522, 2025.

\bibitem{Zhai2026ARXIV}
Z.~Zhai, B.~Li, B.~Xiao, M.~Li, and X.~Wang, ``{Adaptive Test-Time Compute
  Allocation for Reasoning LLMs via Constrained Policy Optimization},'' arXiv
  preprint arXiv:2604.14853, 2026.

\bibitem{Gonzalez2026ARXIV}
M.~Gonz\`{a}lez I~Catal\`{a}, H.~S\'{a}ez~de Oc\'{a}riz~Borde, G.~D.
  Monta\~{n}ez, and P.~Li\`{o}, ``{The Stepwise Informativeness Assumption: Why
  are Entropy Dynamics and Reasoning Correlated in LLMs?}'' arXiv preprint
  arXiv:2604.06192, 2026.

\bibitem{Zhang2025ARXIVb}
A.~Zhang, Y.~Chen, J.~Pan, C.~Zhao, A.~Panda, J.~Li, and H.~He, ``{Reasoning
  Models Know When They're Right: Probing Hidden States for
  Self-Verification},'' arXiv preprint arXiv:2504.05419, 2025.

\bibitem{Tang2026ARXIV}
Z.~Tang, S.~Li, H.~Cui, Z.~Huang, J.~Guo, T.~Wang, Y.~Wu, and W.~Jia, ``{LASER:
  Load-Aware Serving with Early-Exit for Reasoning LLMs at the Edge},'' arXiv
  preprint arXiv:2606.31580, 2026.

\bibitem{Alomrani2025ARXIV}
M.~A. Alomrani, Y.~Zhang, D.~Li, Q.~Sun \emph{et~al.}, ``{Reasoning on a
  Budget: A Survey of Adaptive and Controllable Test-Time Compute in LLMs},''
  arXiv preprint arXiv:2507.02076, 2025.

\bibitem{Yang2024ARXIV}
Z.~Yang, Y.~Yang, C.~Zhao, Q.~Guo, W.~He, and W.~Ji, ``{PerLLM: Personalized
  Inference Scheduling with Edge-Cloud Collaboration for Diverse LLM
  Services},'' arXiv preprint arXiv:2405.14636, 2024.

\bibitem{Ye2025ARXIV}
S.~Ye, B.~Ouyang, L.~Zeng, T.~Qian, X.~Chu, J.~Tang, and X.~Chen, ``{Jupiter:
  Fast and Resource-Efficient Collaborative Inference of Generative LLMs on
  Edge Devices},'' arXiv preprint arXiv:2504.08242, 2025.

\bibitem{Feng2025ICLR}
T.~Feng, Y.~Shen, and J.~You, ``{GraphRouter: A Graph-based Router for LLM
  Selections},'' in \emph{International Conference on Learning
  Representations}, 2025.

\bibitem{Dong2026TCCN}
L.~Dong, J.~Huang, and R.~W. Heath, ``{Transformer-Based Dynamic Resource
  Allocation for Multi-Carrier NOMA Systems},'' \emph{IEEE Transactions on
  Cognitive Communications and Networking}, vol.~12, pp. 4926--4941, 2026.

\bibitem{Fang2025JSAC}
Z.~Fang, J.~Wang, Y.~Ma, Y.~Tao, Y.~Deng, X.~Chen, and Y.~Fang, ``{R-ACP:
  Real-Time Adaptive Collaborative Perception Leveraging Robust Task-Oriented
  Communications},'' \emph{IEEE Journal on Selected Areas in Communications},
  vol.~43, no.~12, pp. 4215--4230, 2025.

\bibitem{Liu2026ARXIV}
G.~Liu, H.~Du, and K.~Huang, ``{MORES: Mobile Reasoning-as-a-Service via
  Distributed LLM Inference-Time Scaling},'' arXiv preprint arXiv:2607.08116,
  2026.

\end{thebibliography}
